\documentclass[aip,pop,reprint,amsmath,amssymb,floatfix]{revtex4-2}

\usepackage{bm}
\usepackage{graphicx}
\usepackage{booktabs}
\usepackage{xcolor}
\usepackage{pgfplots}
\usepackage[colorlinks=true,linkcolor=blue!60!black,citecolor=blue!60!black,urlcolor=blue!60!black]{hyperref}
\hypersetup{pdftitle={Orbit-invariant gyrokinetic eigenvalue solutions in stellarator flux tubes with many magnetic wells},
    pdfauthor={Jingyi Yu and Huasheng Xie}}
\usetikzlibrary{calc}
\usepgfplotslibrary{groupplots,fillbetween}
\pgfplotsset{
  compat=1.18,
  paper/.style={
    width=0.47\textwidth, height=0.3\textwidth,
    grid=major, grid style={gray!20, line width=0.3pt},
    axis line style={gray!70}, tick style={gray!70},
    tick label style={font=\scriptsize}, label style={font=\small}, title style={font=\small},
    legend style={draw=none, fill=none, font=\scriptsize, /tikz/every even column/.append style={column sep=0.8em}},
    legend cell align=left,
    unbounded coords=discard, scaled ticks=false,
    yticklabel style={/pgf/number format/fixed, /pgf/number format/precision=3},
    every axis plot/.append style={line width=0.8pt},
  },
  gene/.style={only marks, mark=square, mark size=1.7pt, black, mark options={line width=0.6pt}},
  stella/.style={only marks, mark=triangle, mark size=2.1pt, orange!85!black, mark options={line width=0.6pt}},
  mgk curve/.style={blue!70!black, mark=*, mark size=1.0pt},
  second mode/.style={only marks, mark=o, violet!85!black, mark size=3.2pt, mark options={line width=0.8pt}},
  beta4/.style={blue!70!black},
  beta3/.style={orange!85!black},
  mgk mode/.style={line width=2.2pt, opacity=0.45, no marks},
  gene mode/.style={line width=0.7pt, dash pattern=on 2.5pt off 1.5pt, no marks},
  chain end/.style={only marks, mark=triangle, mark size=2.3pt, red!75!black, mark options={line width=0.6pt}},
  not converged/.style={only marks, mark=x, mark size=2.6pt, gray},
}
\newcommand{\figdata}{figures/data}
\newcommand{\esseries}[2]{%
  \addplot[mgk curve] table[x=k, y=#2] {\figdata/#1_mgk.dat};
  \addplot[gene] table[x=k, y=#2] {\figdata/#1_gene.dat};
  \addplot[stella] table[x=k, y=#2] {\figdata/#1_stella.dat};}
\newcommand{\eslegend}{\legend{MGK, GENE (published), stella (published)}}
\newcommand{\betaseries}[2]{%
  \addplot[mgk curve, mark size=1.4pt, forget plot] table[x=beta, y=#2] {\figdata/cbc_beta_#1_mgk.dat};
  \addplot[gene, forget plot] table[x=beta, y=#2] {\figdata/cbc_beta_#1_gene.dat};
  \addplot[chain end, forget plot] table[x=beta, y=#2] {\figdata/cbc_beta_#1_edge.dat};}
\newcommand{\betafits}[1]{%
  \addplot[not converged, forget plot] table[x=beta, y=#1] {\figdata/cbc_beta_apbp_nc.dat};
  \addplot[not converged, red!75!black, forget plot] table[x=beta, y=#1] {\figdata/cbc_beta_apbp_ncedge.dat};}
\newcommand{\ii}{\mathrm{i}}
\newcommand{\dd}{\mathrm{d}}
\newcommand{\bhat}{\hat{\bm b}}
\newcommand{\sfA}{\mathsf A}
\newcommand{\sfB}{\mathsf B}
\begin{document}

\title{Orbit-invariant gyrokinetic eigenvalue solutions in stellarator flux tubes with many magnetic wells}

\author{Jingyi Yu}
\affiliation{School of Physics, Peking University, Beijing 100871, China}
\affiliation{Beijing VeloAlpha Technology Co., Ltd., Beijing 100080, China}

\author{Huasheng Xie}
\email[Author to whom correspondence should be addressed: ]{huashengxie@gmail.com; huashengxie@veloalpha.cn}
\affiliation{Beijing VeloAlpha Technology Co., Ltd., Beijing 100080, China}

\date{\today}

\begin{abstract}
We extend the orbit-invariant gyrokinetic eigenvalue code MGK to three-dimensional stellarator flux tubes
containing many magnetic wells, resolving competing electrostatic and electromagnetic microinstabilities.
By integrating each connected trapped-orbit family separately in pitch angle and parameterizing orbits in
physical bounce time, the formulation resolves slow particle passage near interior field maxima while keeping
the kinetic equation one-dimensional along every orbit. For electromagnetic perturbations, applying the discrete
orbit streaming-and-drift operator to the complete gyroaveraged field preserves cancellation of large parallel
electron currents and eliminates spurious zero-gradient instabilities. We validate magnetic compression in the
Cyclone base case and study ion-temperature-gradient (ITG) modes, trapped-electron modes (TEMs), and kinetic
ballooning modes (KBMs) in Wendelstein~7-X (W7-X) high mirror. Multi-branch tracking recovers all dominant
electrostatic roots across branch crossings, while at $\beta_e=2\%$ ($k_y\rho_s=0.3$) MGK separates two
coexisting modes with close growth rates and distinct real frequencies, identifying the ITG-to-KBM transition as
an exchange of dominance rather than a marginal KBM threshold. Localized KBMs agree with GENE within 1.17\% in
growth rate, and tests in the 149-well W7-X standard and quasi-axisymmetric equilibria confirm generality across
three-dimensional geometries. A 16-point W7-X high-mirror electromagnetic $k_y$ scan completes in 311\,s on a
single 16\,GB GPU, running 101--190 times faster per continuation step than GENE time integration on 24 CPU cores.
\end{abstract}

\maketitle

% =====================================================================================================
\section{Introduction}\label{sec:intro}

In a stellarator flux tube, the magnetic field strength $B$ can exhibit many local minima of unequal depth
within a single poloidal turn \cite{faber2018}. When two adjacent wells are separated by an interior maximum
$B_h$, particles with $E/\mu$ just below $B_h$ remain localized in separate wells and sample different magnetic
drifts and mode structures, whereas particles with $E/\mu$ just above $B_h$ traverse both wells while moving
slowly across the barrier. These multi-well orbits directly influence the ion-temperature-gradient (ITG) modes,
trapped-electron modes (TEMs), and finite-$\beta$ kinetic ballooning modes (KBMs) that govern turbulent
transport \cite{aleynikova2018,mckinney2021,mulholland2023,ishizawa2015,shen2025} and enter quasilinear
transport models \cite{staebler2007,bourdelle2016,vandeplassche2020} and equilibrium optimization
\cite{mackenbach2023,morren2026}.

Computing linear microinstability spectra with initial-value solvers
\cite{jenko2000gene,gorler2011,barnes2019stella,baumgaertel2011,peeters2009gkw} becomes slow when two unstable
modes have close growth rates, because their relative amplitude evolves as $\exp[(\gamma_2-\gamma_1)t]$ and the
time signal beats repeatedly before one mode dominates. An eigenvalue formulation instead resolves individual
complex frequencies directly \cite{rewoldt1999,kotschenreuther1995,belli2010,xie2017mgk}, distinguishing an
exchange of dominance between coexisting branches from a marginal-stability threshold.

In the single-well tokamak formulation of MGK \cite{luo2026orbit}, energy and magnetic moment divide the
collisionless kinetic response into independent one-dimensional orbit blocks coupled only through the field
equations. Eliminating the orbit blocks algebraically leaves a reduced Schur system for the fields alone,
enabling direct shift-and-invert solves near any target frequency \cite{kotschenreuther1995,belli2010,gkx}
without iteratively inverting the full kinetic operator \cite{kammerer2008,roman2010,merz2012}. Extending this
approach to electromagnetic stellarator plasmas requires solving two distinct numerical problems. First, the
common trapped-particle pitch grid and sinusoidal bounce coordinate of Ref.~\onlinecite{luo2026orbit} fail to
resolve shallow wells and slow passage across interior maxima of $B$. Second, at finite $\beta$, large
compensating terms in the parallel electron current associated with $A_\parallel$ must cancel consistently under
discretization \cite{hatzky2007}.

This work develops the multi-well orbit discretization, bounce-time parameterization, consistent electromagnetic
differentiation, and multi-branch screening required for three-dimensional flux tubes. The physical model and
numerical formulation are presented in Secs.~\ref{sec:model} and \ref{sec:numerics}, followed by tokamak
validation (Sec.~\ref{sec:cbc}), electrostatic and electromagnetic results in W7-X high mirror
(Sec.~\ref{sec:high-mirror}), tests in stronger-ripple W7-X standard and quasi-axisymmetric equilibria
(Sec.~\ref{sec:multiwell}), computational performance (Sec.~\ref{sec:performance}), and conclusions
(Sec.~\ref{sec:conclusions}).

% =====================================================================================================
\section{Physical model}\label{sec:model}

\subsection{Linear gyrokinetic equation}\label{sec:gk}
We consider local, collisionless perturbations in a flux tube with radial coordinate $x$, binormal coordinate
$y$, and field-line coordinate $\theta$. Perturbations vary as $\exp(\ii k_x x + \ii k_y y - \ii\omega t)$,
where $\omega = \omega_r + \ii\gamma$, $\gamma > 0$ denotes growth, and $\omega_r > 0$ denotes propagation in
the ion diamagnetic direction (matching GENE). Decomposing each species' perturbed distribution as
$\delta f_s = -q_s\phi F_{0s}/T_s + h_s$ about a Maxwellian equilibrium $F_{0s}$, the nonadiabatic distribution
$h_s(\theta, E, \mu, \sigma)$ obeys
\begin{multline}\label{eq:gk}
\left(-\ii\omega + v_\parallel\bhat\cdot\nabla + \ii\omega_{ds}\right)h_s \\
 = -\ii\,\frac{q_sF_{0s}}{T_s}\left(\omega - \omega_{*s}^T\right)\chi_s ,
\end{multline}
where $E$ is kinetic energy, $\mu$ is magnetic moment, and $\sigma = \operatorname{sgn}v_\parallel$. The
parallel derivative is evaluated at fixed $(E,\mu)$, with reflection handled by reversing $\sigma$ at turning
points \cite{luo2026orbit}. The magnetic drift frequency $\omega_{ds} = \bm k_\perp\cdot\bm v_{ds}$ combines the
curvature ($\propto v_\parallel^2$) and $\nabla B$ ($\propto v_\perp^2/2$) drifts, retaining the equilibrium
pressure-gradient contribution to curvature drift in the electromagnetic stellarator cases. The diamagnetic
frequency is $\omega_{*s}^T = (cT_s/q_sB)\,\bm k_\perp\cdot(\bhat\times\nabla\ln F_{0s})$, with
$\nabla\ln F_{0s} = \nabla\ln n_s + (E/T_s - 3/2)\nabla\ln T_s$. The gyroaveraged generalized potential is
\begin{equation}\label{eq:chi}
\begin{split}
\chi_s &= J_0(a_s)\left(\phi - \frac{v_\parallel}{c}A_\parallel\right)
 + \frac{m_sv_\perp^2}{q_s}\,\frac{J_1(a_s)}{a_s}\,\frac{\delta B_\parallel}{B},\\
a_s &= \frac{k_\perp v_\perp}{\Omega_s},
\end{split}
\end{equation}
where $\phi$, $A_\parallel$, and $\delta B_\parallel$ are the electrostatic potential, parallel vector
potential, and compressional magnetic perturbation, $\Omega_s$ is the cyclotron frequency, and $J_0$, $J_1$ are
Bessel functions of the first kind.

Introducing the complementary distribution \cite{luo2026orbit}
\begin{equation}\label{eq:g}
g_s = h_s - \frac{q_sF_{0s}}{T_s}\chi_s
\end{equation}
isolates $\omega$ on $g_s$ alone and converts Eq.~\eqref{eq:gk} into
\begin{equation}\label{eq:gform}
\begin{split}
\omega g_s ={}& -\ii\left(v_\parallel\bhat\cdot\nabla + \ii\omega_{ds}\right)
 \left(g_s + \frac{q_sF_{0s}}{T_s}\chi_s\right)\\
 &- \omega_{*s}^T\,\frac{q_sF_{0s}}{T_s}\,\chi_s .
\end{split}
\end{equation}

\subsection{Field equations}\label{sec:fields}
In Gaussian units, quasineutrality, parallel Amp\`ere's law, and perpendicular pressure balance close the
system:
\begin{align}
\sum_s\frac{q_s^2n_s}{T_s}\,\phi &= \sum_s q_s\int\dd^3v\,J_0(a_s)\,h_s, \label{eq:qn}\\
k_\perp^2A_\parallel &= \frac{4\pi}{c}\sum_s q_s\int\dd^3v\,v_\parallel J_0(a_s)\,h_s, \label{eq:ampere}\\
\frac{\delta B_\parallel}{B} &= -\frac{4\pi}{B^2}\sum_s\int\dd^3v\,m_sv_\perp^2\,\frac{J_1(a_s)}{a_s}\,h_s.
\label{eq:bpar}
\end{align}
Perpendicular lengths are normalized to $\rho_\mathrm{ref}=v_{T,i}/\Omega_{i,\mathrm{ref}}$ with
$v_{T,i}=(T_i/m_i)^{1/2}$, and $(\phi, A_\parallel, \delta B_\parallel)$ to $(T_i/e, \rho_\mathrm{ref}B_\mathrm{ref}, B_\mathrm{ref})$,
so the left-hand sides of Eqs.~\eqref{eq:ampere} and \eqref{eq:bpar} carry factors $2k_\perp^2/\beta_\mathrm{ref}$
and $2/\beta_\mathrm{ref}$, where $\beta_\mathrm{ref}=8\pi n_iT_i/B_\mathrm{ref}^2$ (equal to $\beta_e$ for
singly charged ions with $T_e=T_i$). Setting $A_\parallel=\delta B_\parallel=0$ recovers the electrostatic limit,
and adiabatic electrons retain only $(e^2n_e/T_e)\phi$ on the left-hand side of Eq.~\eqref{eq:qn}.

Substituting $h_s = g_s + (q_sF_{0s}/T_s)\chi_s$ into Eqs.~\eqref{eq:qn}--\eqref{eq:bpar} combines with
Eq.~\eqref{eq:gform} into the generalized eigenvalue problem
\begin{equation}\label{eq:gep}
\begin{split}
\sfA\bm x &= \omega\,\sfB\bm x, \\
\bm x &= (g_1, \dots, g_{N_s}, \psi), \qquad \sfB = \operatorname{diag}(\mathsf I, 0),
\end{split}
\end{equation}
where $\psi=(\phi, A_\parallel, \delta B_\parallel)$ and $\sfB$ is singular because the field equations contain
no time derivatives \cite{luo2026orbit}.

\subsection{Flux tubes and parallel boundary conditions}\label{sec:geometry}
For the Cyclone base case, we use the circular $s$--$\alpha$ equilibrium with $B = B_0/(1+\epsilon\cos\theta)$,
$g^{xx}=1$, $g^{xy}=\hat s\theta$, $g^{yy}=1+(\hat s\theta)^2$, geometric drift factor
$\cos\theta+\hat s\theta\sin\theta$, and $\bhat\cdot\nabla\theta=1/(qR_0)$. On this open ballooning domain, the
fields and incoming distribution vanish at $\theta=\pm L_\theta$, with $L_\theta=7\pi$ for electrostatic modes
and $15\pi$ for electromagnetic modes.

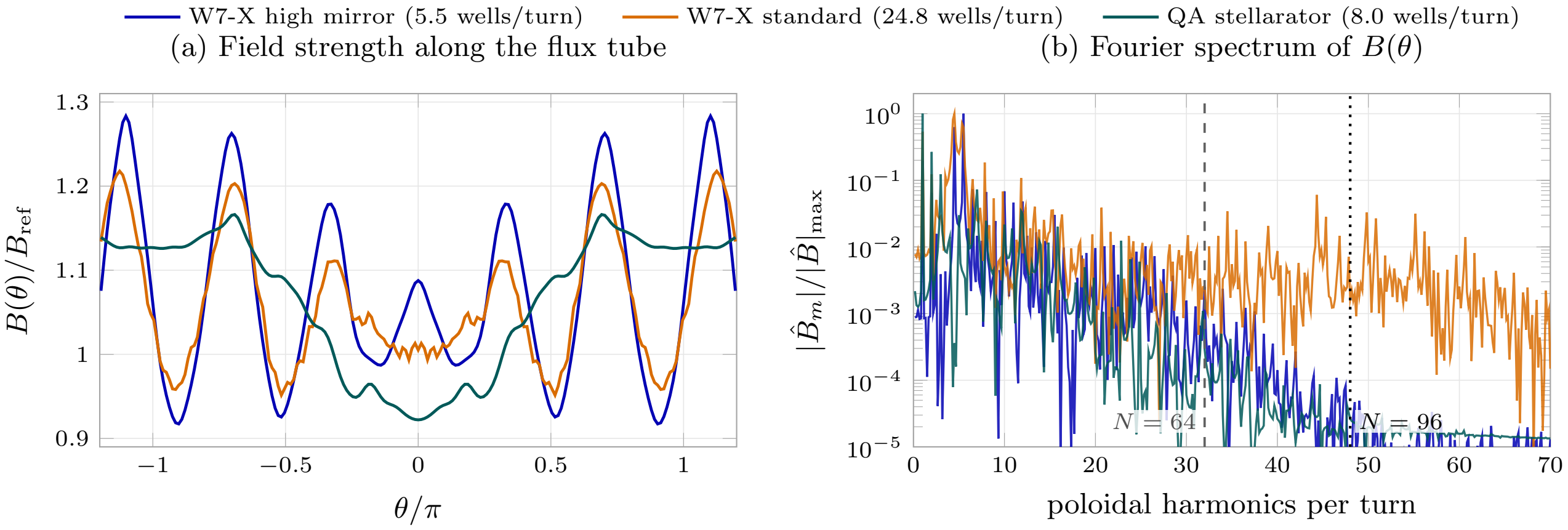
\begin{figure*}[tbp]\centering
% Field strength and Fourier amplitudes over six poloidal turns.
\begin{tikzpicture}
\begin{groupplot}[paper, group style={group size=2 by 1, horizontal sep=1.9cm}]
\nextgroupplot[title={(a) Field strength along the flux tube},
    xlabel={$\theta/\pi$},
    ylabel={$B(\theta)/B_\mathrm{ref}$},
    xmin=-1.2, xmax=1.2, ymin=0.89, ymax=1.31,
    xtick={-1.0,-0.5,0,0.5,1.0},
    legend to name=geomlegend,
    legend columns=3,
    legend style={draw=none, fill=none, font=\scriptsize, /tikz/every even column/.append style={column sep=1.0em}}]
  \addplot[blue!70!black, line width=0.9pt] table[x=theta_pi, y=B] {\figdata/geom_high_mirror_B.dat};
  \addlegendentry{W7-X high mirror (5.5 wells/turn)}
  \addplot[orange!85!black, line width=0.9pt] table[x=theta_pi, y=B] {\figdata/geom_standard_B.dat};
  \addlegendentry{W7-X standard (24.8 wells/turn)}
  \addplot[teal!70!black, line width=0.9pt] table[x=theta_pi, y=B] {\figdata/geom_qa_B.dat};
  \addlegendentry{QA stellarator (8.0 wells/turn)}
\nextgroupplot[title={(b) Fourier spectrum of $B(\theta)$},
    xlabel={poloidal harmonics per turn},
    ylabel={$|\hat B_m|/|\hat B|_{\max}$},
    ymode=log, xmin=0, xmax=70, ymin=1e-5, ymax=2,
    xtick={0,10,20,30,40,50,60,70}]
  \addplot[blue!70!black, line width=0.65pt, opacity=0.85] table[x=m_turn, y=amp] {\figdata/geom_high_mirror_spec.dat};
  \addplot[orange!85!black, line width=0.65pt, opacity=0.85] table[x=m_turn, y=amp] {\figdata/geom_standard_spec.dat};
  \addplot[teal!70!black, line width=0.65pt, opacity=0.85] table[x=m_turn, y=amp] {\figdata/geom_qa_spec.dat};
  \addplot[gray!75!black, dashed, line width=0.7pt] coordinates {(32, 1e-5) (32, 2)};
  \addplot[black, dotted, line width=0.8pt] coordinates {(48, 1e-5) (48, 2)};
  \node[anchor=south east, font=\scriptsize, text=gray!60!black, fill=white, fill opacity=0.8, text opacity=1, inner sep=1pt] at (axis cs:31.5, 1.6e-5) {$N=64$};
  \node[anchor=south west, font=\scriptsize, text=black, fill=white, fill opacity=0.8, text opacity=1, inner sep=1pt] at (axis cs:48.5, 1.6e-5) {$N=96$};
\end{groupplot}
\node[anchor=south] at ($(group c1r1.north)!0.5!(group c2r1.north)+(0,0.45cm)$) {\pgfplotslegendfromname{geomlegend}};
\end{tikzpicture}
\caption{Magnetic wells in the three stellarator equilibria. (a) Central portion of the field line illustrating
the fine modular-coil modulation of $B$ in W7-X standard. (b) Fourier amplitudes of $B$ sampled at 1024 points
over six turns. Vertical lines mark Nyquist harmonics for 64 and 96 points per turn; W7-X standard retains
appreciable spectral energy beyond 32 harmonics per turn.}\label{fig:geometries}
\end{figure*}

For stellarators, the geometry is extracted from three-dimensional VMEC equilibria
\cite{hirshman1983,xanthopoulos2009} along the $\alpha=0$ field line at normalized toroidal flux $s_0=0.64$
over six poloidal turns, $\theta\in[-6\pi,6\pi)$ (passing through the bean-shaped cross section in W7-X
\cite{gonzalezjerez2022}). Table~\ref{tab:configs} and Fig.~\ref{fig:geometries} summarize the three equilibria
examined here. Whereas GENE connects multiple radial wavenumbers via twist-and-shift boundary conditions
\cite{beer1995,martin2018}, MGK imposes single-$k_x$ periodicity on the fields and passing particles ($k_x=0$
except in the radial-wavenumber scan of Sec.~\ref{sec:high-mirror-itg}). Modes localized well inside the tube
are insensitive to this end treatment, which we verify explicitly by doubling the tube length in
Sec.~\ref{sec:high-mirror-kbm}.

\begin{table*}[tbp]\centering
\caption{Stellarator flux tubes investigated along the $\alpha = 0$ field line at $s_0 = 0.64$ over six poloidal
turns. Magnetic wells are counted from local extrema of the interpolated $B(\theta)$, and $m_\mathrm{geom}$ is
the poloidal harmonic per turn containing 99.9\% of the geometric spectral power (Sec.~\ref{sec:grid}).}
\label{tab:configs}
\footnotesize
\begin{tabular*}{\textwidth}{@{\extracolsep{\fill}}llll@{}}\toprule
 & W7-X high mirror & W7-X standard & Quasi-axisymmetric \cite{qaEquilibrium}\\\midrule
Magnetic shear $\hat s$ & $-0.105$ & $-0.23$ & $-0.672$\\
Wells in six turns (mean per turn) & 33 (5.5) & 149 (24.8) & 48 (8.0)\\
$m_\mathrm{geom}$ per turn & 27.3 & 61.7 & 27--28\\
Parallel grid points, electrostatic / electromagnetic & 385 / 257 & 577 / 577 & 385 / 289\\
Comparison & GENE and stella & GENE & GENE (blind)\\
Section & \ref{sec:high-mirror} & \ref{sec:multiwell} & \ref{sec:multiwell}\\\bottomrule
\end{tabular*}
\end{table*}

% =====================================================================================================
\section{Orbit-based numerical formulation}\label{sec:numerics}

\subsection{Orbit blocks and Schur reduction}\label{sec:blocks}
We parameterize velocity space by speed $v$ and pitch $\lambda = \mu/E = v_\perp^2/(v^2B)$, with
$v_\parallel = \sigma v[1-\lambda B(\theta)]^{1/2}$ and reference pitch cosine
$\xi_0 = (1-\lambda B_{\min})^{1/2}$. The accessible set for pitch $\lambda$ is
$\mathcal A_\lambda = \{\theta : B(\theta) \le 1/\lambda\}$. Passing particles ($\lambda < 1/B_{\max}$) traverse
the entire tube for each sign of $v_\parallel$, whereas each connected component of $\mathcal A_\lambda$ for
trapped particles defines a distinct closed orbit spanning both signs of $v_\parallel$ between its turning
points. Discretizing Eq.~\eqref{eq:gform} along every orbit $o$ (implicitly including species) produces the
block-arrow eigenvalue problem
\begin{equation}\label{eq:blocks}
\begin{pmatrix}
\mathsf L_1 & & & \mathsf D_1\\
 & \ddots & & \vdots\\
 & & \mathsf L_P & \mathsf D_P\\
\mathsf Q_1 & \cdots & \mathsf Q_P & \mathsf P
\end{pmatrix}
\begin{pmatrix}\bm g_1\\ \vdots\\ \bm g_P\\ \bm\psi\end{pmatrix}
= \omega
\begin{pmatrix}\bm g_1\\ \vdots\\ \bm g_P\\ 0\end{pmatrix},
\end{equation}
where $\mathsf L_o$ represents streaming and magnetic drift, $\mathsf D_o$ the field drive, $\mathsf Q_o$ the
velocity moments of orbit $o$, and $\mathsf P$ the static field response.

Modes near a complex shift $\zeta$ are computed via shift-and-invert Arnoldi iteration
\cite{saad1980,sorensen1992} on $(\sfA-\zeta\sfB)^{-1}\sfB$. Solving $(\sfA-\zeta\sfB)\bm y = \bm r$ by block
elimination gives
\begin{equation}\label{eq:schur}
\begin{aligned}
(\mathsf L_o - \zeta)\bm z_o &= \bm r_o,\\
\mathsf S_\zeta\bm y_\psi &= \bm r_\psi - \sum_o\mathsf Q_o\bm z_o,\\
\bm y_o &= \bm z_o - \mathsf R_o\bm y_\psi,
\end{aligned}
\end{equation}
with orbit response operators $\mathsf R_o = (\mathsf L_o-\zeta)^{-1}\mathsf D_o$ and field Schur complement
$\mathsf S_\zeta = \mathsf P - \sum_o\mathsf Q_o\mathsf R_o$ \cite{luo2026orbit}. The reduction is exact for
arbitrary multi-well geometry, and one factorization of $\mathsf S_\zeta$ recovers several neighboring roots.

\subsection{Trapped orbits in multi-well fields}\label{sec:wells}
As the turning field $B_{\rm t} = 1/\lambda$ increases past a local minimum of $B$, a new trapped orbit opens;
once $B_{\rm t}$ exceeds an intervening maximum $B_h$, two adjacent wells merge into a single multi-well orbit
[Fig.~\ref{fig:wells}(a)]. Local extrema of the periodic cubic interpolant of $B(\theta)$ therefore partition
trapped velocity space into distinct orbit families $\nu$ on pitch intervals $I_\nu = [a_\nu, b_\nu]$ (counting
intervals wrapping across the periodic boundary as one, without assuming well symmetry).

Because shallow wells occupy very narrow pitch intervals that a single shared trapped-particle quadrature
\cite{luo2026orbit} misses, we integrate over each interval $I_\nu$ separately (omitting intervals narrower than
$10^{-6}$ in $\xi_0$) and project each orbit's moments only onto positions it reaches. Passing particles use
Gauss--Legendre quadrature \cite{golub1969} on $[\xi_\mathrm{sep}, 1]$, with
$\xi_\mathrm{sep}=(1-B_{\min}/B_{\max})^{1/2}$. Trapped particles map $[0,1]$ Gauss nodes $(u_j,w_j)$ onto
$I_\nu$ via
\begin{equation}\label{eq:pitchmap}
\begin{split}
\xi_{0,j} &= a_\nu + (b_\nu - a_\nu)f(u_j), \\
\tilde w_j &= (b_\nu - a_\nu)f'(u_j)w_j,
\end{split}
\end{equation}
with $f(u)=2u-u^2$ for single-well orbits and $f(u)=3u^2-2u^3$ for multi-well orbits, clustering nodes where
particles approach local field maxima with small $v_\parallel$. On tubes exceeding ten wells per turn (such as
W7-X standard), each family of width $\Delta\xi_\nu = b_\nu - a_\nu$ receives
$\lceil n(\Delta\xi_\nu/0.025)^{1/2}\rceil$ pitch points (capped by the nominal count $n$ and bounded below by
3, or 2 for $n<8$). In W7-X standard ($n=12$, 577 parallel points), this adaptive allocation lowers the unknown
count from $9.26\times10^6$ to $6.70\times10^6$ while shifting TEM frequencies by only 0.008--0.011\%.

The pitch Jacobian $J_\mathrm{loc} = (B/B_{\min})|v_{\parallel0}|/|v_\parallel|$ shares the same $1/|v_\parallel|$
factor as the orbit transit time \cite{luo2026orbit}. Speed is discretized with Gauss--Legendre quadrature on
$[0, 5v_{T,s}]$ (bounding energy at $12.5\,T_s$), using 16 speeds for ITG modes, 24 for TEMs, and 8 for KBMs
unless noted otherwise.

\subsection{Physical bounce-time coordinate}\label{sec:bounce}
At a simple turning point, $1-\lambda B$ vanishes linearly and a sinusoidal coordinate removes the square-root
singularity \cite{luo2026orbit}. Near an interior maximum at $\theta_h$, however, a barely passing particle sees
$1-\lambda B \simeq \varepsilon_h + c_h(\theta-\theta_h)^2$, so the transit time across the barrier diverges
logarithmically as $\varepsilon_h\to0^+$. A sinusoidal coordinate concentrates points at the outer turning
points and severely under-resolves the interior maximum.

We instead place nodes uniformly in physical bounce time. With $\dot\theta = G(\theta)v_\parallel$ and
$G=\bhat\cdot\nabla\theta$, define
\begin{equation}\label{eq:time}
\begin{split}
T(\theta) &= \int_{\theta_L}^{\theta}\frac{\dd\theta'}{|G(\theta')|\,[1-\lambda B(\theta')]^{1/2}}, \\
H &= T(\theta_R),
\end{split}
\end{equation}
so that $T(\theta)/v$ is the travel time from $\theta_L$ to $\theta$ and $2H/v$ is the bounce period. The bounce
phase---$\chi_b = -\pi/2 + \pi T/H$ on the outward leg and $3\pi/2 - \pi T/H$ on the return leg---advances at
constant rate $\dot\chi_b = \pi v/H$, reducing parallel streaming on the $2\pi$-periodic orbit to
$(\pi v/H)\partial_{\chi_b}$, which we evaluate via Fourier spectral differentiation. Because $\theta(\chi_b)$
is independent of particle speed, Eq.~\eqref{eq:time} is integrated once per pitch (via sine substitution at the
turning points and adaptive composite Gauss--Legendre quadrature to relative tolerance $10^{-10}$) and inverted
by monotone cubic interpolation with three Newton steps. For an orbit spanning $m$ wells, the nominal bounce
count is $n_b m$ (replaced on tubes with $>10$ wells per turn by an angular-extent estimate adjusted for near-barrier
maxima, reducing the largest $N_b$ in W7-X standard from 1826 to 674), rounded to $4j+2$ so no node sits on the
periodic boundary midpoint.

\begin{figure*}[tbp]\centering
% Synthetic double well B = 1 + 0.06 cos 2theta - 0.10 cos theta (not stellarator data).
% (a) Analytic. Edges of the shaded sets: cos theta = 0 and 5/6 for 1/lambda = 0.94, cos theta = -0.40408 for 1/lambda = 1.
% (b) Larger relative error of the two orbit integrals.
\begin{tikzpicture}
\begin{groupplot}[paper, group style={group size=2 by 1, horizontal sep=2.0cm}]
\nextgroupplot[title={(a) Regions accessible to trapped particles}, xlabel={$\theta$}, ylabel={$B$}, xmin=-pi, xmax=pi, ymin=0.9, ymax=1.17,
    xtick={-3.14159,-1.5708,0,1.5708,3.14159}, xticklabels={$-\pi$,$-\pi/2$,$0$,$\pi/2$,$\pi$}]
  \addplot[name path=B, domain=-pi:pi, samples=241, black, forget plot] {1 + 0.06*cos(deg(2*x)) - 0.10*cos(deg(x))};
  \addplot[name path=merged, domain=-pi:pi, draw=none, forget plot] {1.00};
  \addplot[name path=split, domain=-pi:pi, draw=none, forget plot] {0.94};
  \addplot[teal!18, forget plot] fill between[of=B and merged, soft clip={domain=-1.98676:1.98676}];
  \addplot[teal!60, forget plot] fill between[of=B and split, soft clip={domain=-1.5708:-0.58569}];
  \addplot[teal!60, forget plot] fill between[of=B and split, soft clip={domain=0.58569:1.5708}];
  \addplot[gray, dotted, domain=-pi:pi, forget plot] {0.96};
\nextgroupplot[title={(b) Accuracy of the orbit integrals}, xlabel={points per bounce $N_b$}, ylabel={relative error}, ymode=log,
    xmin=12, xmax=52, xtick={16,24,32,48}, ymin=1e-10, ymax=10,
    legend style={at={(0.98,0.80)}, anchor=north east}]
  \addplot[orange!85!black, mark=*, mark size=1.6pt] table[x=nb, y=sin] {\figdata/bounce_convergence.dat};
  \addplot[teal!70!black, mark=square*, mark size=1.6pt] table[x=nb, y=time] {\figdata/bounce_convergence.dat};
  \legend{Sinusoidal coordinate, Bounce time}
\end{groupplot}
\end{tikzpicture}
\caption{Trapping in a model field $B(\theta)=1+0.06\cos2\theta-0.10\cos\theta$.
(a) Accessible regions for $B_{\rm t}=0.94$ (two wells, dark shading) and $B_{\rm t}=1.00$ (merged interval,
light shading); dotted line marks $B_h=0.96$. (b) Larger relative error in the orbit integrals of $1$ and
$\exp[\cos(\theta-0.3)]$ at $B_{\rm t}=B_h(1+10^{-4})$ versus points per bounce $N_b$.}\label{fig:wells}
\end{figure*}
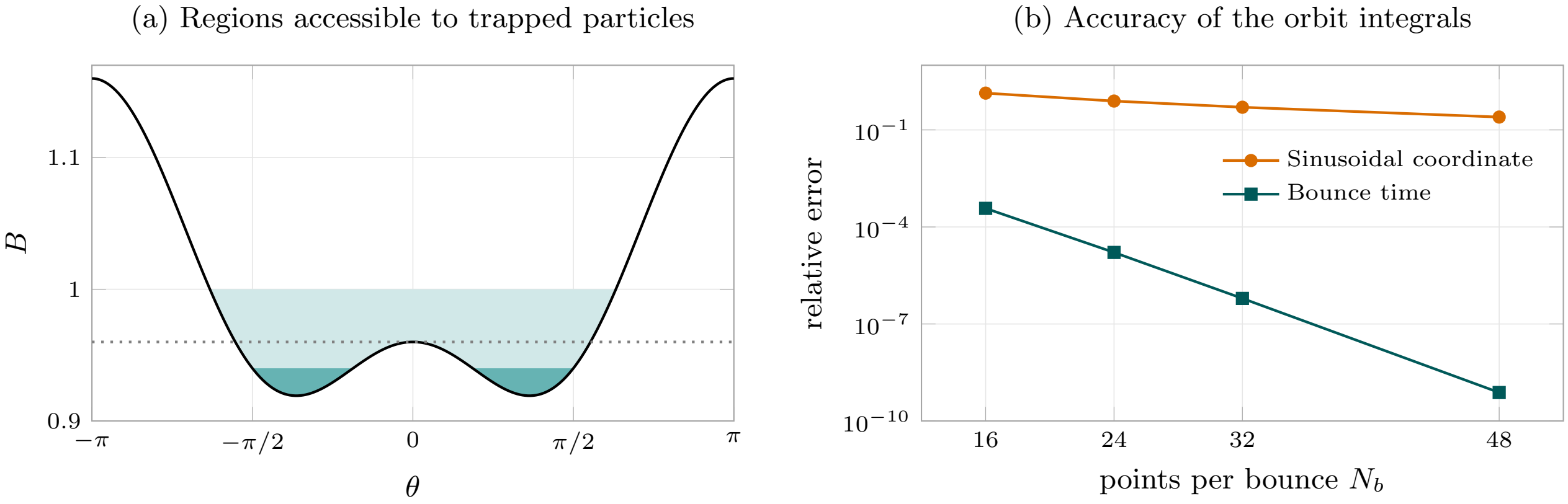

Figure~\ref{fig:wells}(b) compares sinusoidal and bounce-time coordinates for a particle barely clearing the
central maximum of a double well. At 48 points per bounce, the largest quadrature weight drops from 23.3\% to
2.14\% and the test-integral error falls from $0.250$ to $7.59\times10^{-10}$. In full gyrokinetic calculations,
switching to bounce time cuts the W7-X high-mirror TEM growth-rate discrepancy at $k_y\rho_i\simeq11.3$ relative
to published GENE values \cite{gonzalezjerez2022} from 29\% to 7\%.

\subsection{Parallel resolution of the magnetic geometry}\label{sec:grid}
On periodic stellarator tubes, we discretize the fields and passing particles on a uniform Fourier grid with
adjoint field-interpolation and moment-projection operators, avoiding the tiny endpoint weights of the open-domain
Legendre--Gauss--Lobatto grid \cite{luo2026orbit} that otherwise amplify cross-boundary moment errors.

To prevent modular-coil ripples from aliasing into the mode envelope, we remove the mean from five geometric
quantities ($B$, curvature drift, perpendicular metric, $\dd\ln B/\dd\theta$, and $\bhat\cdot\nabla\theta$) and
define $m_\mathrm{geom}$ as the largest poloidal harmonic per turn containing 99.9\% of each quantity's Fourier
power. Because harmonics in $(N/2, N)$ alias to $N-m$ on an $N$-point grid per turn---mapping $m=61.7$ in W7-X
standard directly onto $m=2.3$ at $N=64$, versus $m=34.3$ at $N=96$---we choose $N \ge m_\mathrm{geom} + 16$
from $\{64, 96, 128, 192, 256\}$ (also permitting $N=48$ for KBMs). This gives 64 points per turn for
electrostatic modes in W7-X high mirror and QA, and 96 points per turn in W7-X standard (Table~\ref{tab:configs}).
Turning points are always computed on the finer equilibrium interpolant independently of the field grid.

\subsection{Electromagnetic coupling and current cancellation}\label{sec:coupling}
At long wavelengths, the $A_\parallel$ piece of $(q_sF_{0s}/T_s)\chi_s$ contributes $-n_sq_s^2A_\parallel/(m_sc)$
to the parallel current. Because $1/m_e$ is large, any discretization mismatch with the compensating current from
$g_e$ corrupts the magnetic perturbation \cite{hatzky2007}.

To preserve exact algebraic cancellation, the variable change $h_s \to g_s$ must commute with discretization.
Denoting $(q_sF_{0s}/T_s)\chi_s$ on orbit $o$ by $\mathsf T_o\bm\psi$ and the diagonal $\omega_{*s}^T$ operator
by $\mathsf W_o$, applying the same discrete streaming-and-drift operator $\mathsf L_o$ to the full gyroaveraged
perturbation $\mathsf T_o\bm\psi$ as to $\bm g_o$ yields
\begin{equation}\label{eq:consistent}
\begin{split}
\mathsf D_o^{\rm con} &= (\mathsf L_o-\mathsf W_o)\mathsf T_o, \\
(\omega\mathsf I-\mathsf L_o)\bm h_o &= (\omega\mathsf I-\mathsf W_o)\mathsf T_o\bm\psi,
\end{split}
\end{equation}
which recovers the exact discrete form of Eq.~\eqref{eq:gk} for $\bm h_o=\bm g_o+\mathsf T_o\bm\psi$. In the
field block, sharing identical velocity weights and field interpolation cancels the added current terms in
$\mathsf P-\sum_o\mathsf Q_o\mathsf T_o$ identically. Similarly, using the same positive weights for the density
and $F_{0s}J_0^2$ moments guarantees that the electrostatic polarization block $\mathsf P_{\phi\phi}$ is negative
semidefinite.

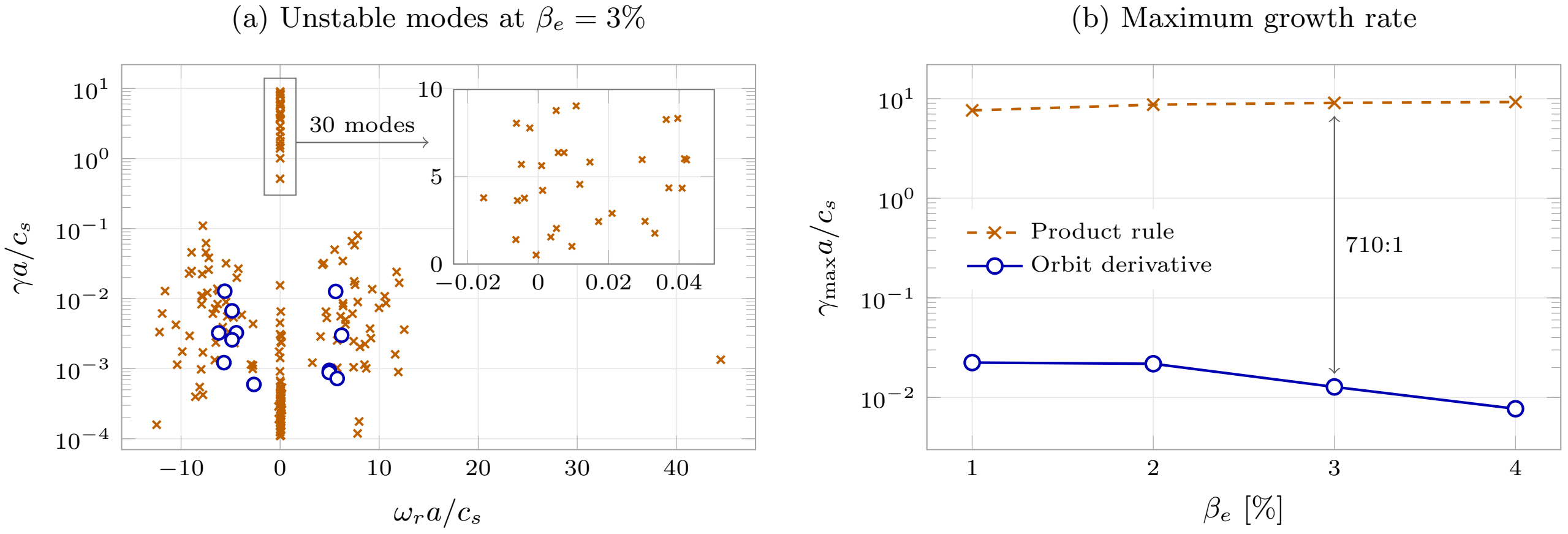
\begin{figure*}[tbp]\centering
% Finite electromagnetic spectrum in W7-X high mirror with vanishing gradients.
\begin{tikzpicture}
\pgfplotsset{
    em product/.style={orange!75!black, mark=x, mark size=1.7pt,
                       mark options={solid, line width=0.7pt}},
    em consistent/.style={blue!70!black, mark=*, mark size=1.6pt,
                          mark options={solid, fill=white, line width=0.8pt}}}
\begin{groupplot}[
    paper, height=0.32\textwidth, ymode=log,
    group style={group name=em, group size=2 by 1, horizontal sep=1.85cm}]
\nextgroupplot[title={(a) Unstable modes at $\beta_e=3\%$},
    xlabel={$\omega_r a/c_s$}, ylabel={$\gamma a/c_s$},
    xmin=-16, xmax=48, xtick={-10,0,10,20,30,40},
    ymin=7e-5, ymax=22, ytick={1e-4,1e-3,1e-2,1e-1,1,10}]
  \addplot[em product,only marks] table[x=omega,y=gamma] {\figdata/em_control_product.dat};
  \addplot[em consistent,only marks,mark size=2pt] table[x=omega,y=gamma] {\figdata/em_control_consistent.dat};
  \draw[black!50,thin] (axis cs:-1.6,0.3) rectangle (axis cs:1.6,14);
  \draw[black!60,->] (axis cs:1.6,1.7) -- (axis cs:15,1.7)
      node[midway,above,font=\scriptsize,text=black] {30 modes};
\nextgroupplot[title={(b) Maximum growth rate},
    xlabel={$\beta_e\ [\%]$}, ylabel={$\gamma_{\max} a/c_s$},
    xmin=0.75, xmax=4.25, xtick={1,2,3,4},
    ymin=3e-3, ymax=22, ytick={1e-2,1e-1,1,10},
    legend style={at={(0.05,0.52)},anchor=west,inner sep=2pt,fill=white}]
  \addplot[em product,dashed,mark size=2.6pt] table[x=beta,y=product] {\figdata/em_control_beta.dat};
  \addplot[em consistent,mark size=2.3pt] table[x=beta,y=consistent] {\figdata/em_control_beta.dat};
  \legend{Product rule,Orbit derivative}
  \draw[black!65,<->,shorten <=4pt,shorten >=4pt]
      (axis cs:3,9.064294352) -- (axis cs:3,0.01276258257)
      node[midway,right,font=\scriptsize,text=black,fill=white] {$710{:}1$};
\end{groupplot}
% Resolve the nearly coincident markers in (a); same coordinates, linear scales.
\begin{axis}[
    paper, scale only axis, width=0.157\textwidth, height=0.105\textwidth,
    at={($(em c1r1.south west)!0.935!(em c1r1.north east)$)}, anchor=north east,
    axis background/.style={fill=white}, axis line style={black!50},
    xmin=-0.024, xmax=0.050, xtick={-0.02,0,0.02,0.04},
    xticklabel style={/pgf/number format/fixed,/pgf/number format/precision=2},
    ymin=0, ymax=10, ytick={0,5,10}, filter discard warning=false]
  \addplot[em product,only marks,mark size=1.35pt,restrict y to domain=0.3:10]
      table[x=omega,y=gamma] {\figdata/em_control_product.dat};
\end{axis}
\end{tikzpicture}
\caption{Effect of parallel differentiation on the electromagnetic spectrum without gradient drive in W7-X high
mirror ($k_x=0$, $k_y\rho_s=0.3$). (a) Modes with $\gamma a/c_s>10^{-4}$ at $\beta_e=3\%$; the inset shows the
30 spurious modes produced by the product rule. (b) Largest growth rate among all 5904 finite eigenvalues versus
$\beta_e$. Both runs share identical polarization and coarse grid (65 parallel points, 2 speeds, 1 passing pitch,
1 trapped pitch per family, 8 points per well).}\label{fig:em-control}
\end{figure*}

By contrast, expanding the product rule before discretization---differentiating the interpolated field and
$v_\parallel J_0$ separately---leaves a finite-grid residual $(\mathsf D_o^{\rm prod}-\mathsf D_o^{\rm con})\bm\psi$.
We test both discretizations in W7-X high mirror with gradients suppressed to $a/L_{n_s}=a/L_{T_s}=10^{-12}$,
diagonalizing $\mathsf L-\mathsf D\mathsf P^{-1}\mathsf Q$ (collecting the orbit blocks of Eq.~\eqref{eq:blocks})
directly on a coarse grid to obtain all 5904 finite eigenvalues (Fig.~\ref{fig:em-control}). At $\beta_e=3\%$, the product rule generates 30 rapidly growing, nearly
nonoscillatory spurious modes ($\gamma a/c_s \ge 0.3$, $|\omega_r| < 0.05\gamma$, residuals $<3\times10^{-14}$).
Switching to the \emph{orbit derivative} of Eq.~\eqref{eq:consistent} eliminates all 30 modes and reduces the
maximum growth rate across the spectrum from 9.06 to 0.0128. The same elimination holds at production 257-point
KBM resolution (Sec.~\ref{sec:selection}). All stellarator runs below use the orbit derivative; the open-domain
tokamak runs retain analytic factor derivatives that remain regular at turning points.

\subsection{Branch tracking, Cayley screening, and localization}\label{sec:selection}
At $k_x=0$ on a stellarator-symmetric periodic tube, the gyrokinetic operator commutes with
$(\theta,v_\parallel)\to(-\theta,-v_\parallel)$, separating eigenmodes into even ($\phi,\delta B_\parallel$ even;
$A_\parallel$ odd) and odd (opposite) parity sectors. Note that periodicity plus odd symmetry forces
$\phi(\pm6\pi)=0$ even if the mode remains large near the ends (where even $A_\parallel$ need not vanish).
Accordingly, we inspect all three fields near the ends and test persistence on doubled flux tubes rather than
relying on endpoint nodes of $\phi$ alone.

Because following a single branch across a parameter scan can miss a faster competing instability
\cite{wilms2026pqls}, electrostatic scans track up to 16 branches simultaneously (triggering local searches
whenever adjacent eigenfunction overlaps drop below 0.9, and seeding from both scan ends for TEMs). For
electromagnetic scans, we pair continuation with a direct growth-rate screen via the generalized Cayley
transformation \cite{garratt1991,meerbergen1994,meerbergen1996,lehoucq2001,elman2012,wilms2026pqls},
\begin{equation}\label{eq:cayley}
\begin{split}
\mathsf C &= (\sfA - s_1\sfB)^{-1}(\sfA - s_2\sfB), \\
s_{1,2} &= \operatorname{Re}\lambda_0 + \ii(\gamma_0 \pm d), \\
\gamma_0 &= \operatorname{Im}\lambda_0 + 0.01|\operatorname{Im}\lambda_0| + 0.001,
\end{split}
\end{equation}
with $d=\max(1,|\lambda_0|/2)$. Every finite eigenfrequency maps to $c=(\omega-s_2)/(\omega-s_1)$, so $|c|>1$
if and only if $\gamma>\gamma_0$, while the algebraic field subspace $\ker\sfB$ maps to $c=1$. Iterating
$\mathsf C$ from a random kinetic perturbation reuses the same Schur matrix factorization at $s_1$ as the
Krylov--Schur solve, flagging any faster mode when the mean logarithmic gain over the second half of iterations
exceeds $10^{-4}$. Applied at production 257-point KBM resolution without gradient drive ($\beta_e=3\%$), this
screen immediately recovers spurious product-rule modes at $\omega a/c_s = 0.111+2.576\ii$ and
$-0.018+5.278\ii$, while detecting no comparable growth under the orbit derivative. Electrostatic stellarator
solves run in single precision (residual $<10^{-3}$), whereas tokamak and electromagnetic solves run in double
precision (residual $<10^{-7}$).

% =====================================================================================================
\section{Tokamak validation: the Cyclone base case}\label{sec:cbc}

Before examining three-dimensional equilibria, we verify the code in the axisymmetric limit, where electron
trapping and magnetic compression are separated from multi-well geometry. Across the six single-well tokamak
cases of Ref.~\onlinecite{luo2026orbit} (including strong-gradient and Miller-geometry TEMs benchmarked against
CGYRO \cite{candy2016cgyro}), the generalized code reproduces the previous complex frequencies to within
$1.7\times10^{-5}$--$1.0\times10^{-3}$.

We then compare MGK directly against GENE in the collisionless Cyclone base case \cite{dimits2000,belli2010}:
$r/a=0.5$, $R_0/a=2.7775$ ($\epsilon=0.18$), $q=1.4$, $\hat s=0.786$, $\alpha=0$, $T_i=T_e$, $a/L_n=0.8$,
$a/L_T=2.48$, $(m_i/m_e)^{1/2}=60$, and $k_\theta\rho_s=0.25$, with frequencies in $c_s/R_0$,
$c_s=(T_e/m_i)^{1/2}$, and $\rho_s=c_s/\Omega_{i,\mathrm{ref}}$. GENE uses $N_x=15$ connected radial wavenumbers, $N_\theta=32$ points per turn,
$N_{v_\parallel}=48$, and $N_\mu=16$ with standard hyperdiffusion. In the electrostatic limit ($L_\theta=7\pi$,
169--225 parallel points in MGK), adiabatic-electron ITG modes agree with GENE across $\epsilon=0.02, 0.10, 0.18$
within 0.05\% in $\gamma$ and 0.02\% in $\omega_r$ (eigenfunction overlap 1.0000). With kinetic electrons, MGK
captures the strong $\epsilon$-dependent destabilization (raising $\gamma R_0/c_s$ from 0.243 to 0.440 in GENE
at $\epsilon=0.18$) with 0.999 eigenfunction overlap, though MGK growth rates sit 3.2--5.4\% higher. For the
$a/L_{T_i}=0$ TEM at $\epsilon=0.18$, refining $N_{v_\parallel}$ in GENE from 48 to 96 and 128 narrows the
growth-rate discrepancy relative to MGK from 18.5\% to 4.9\% and 3.1\% \cite{rewoldt2007}, while increasing the
complex potential overlap $C_\phi = |\langle\phi_1,\phi_2\rangle|/(\|\phi_1\|\|\phi_2\|)$ from 0.988 to 0.997.

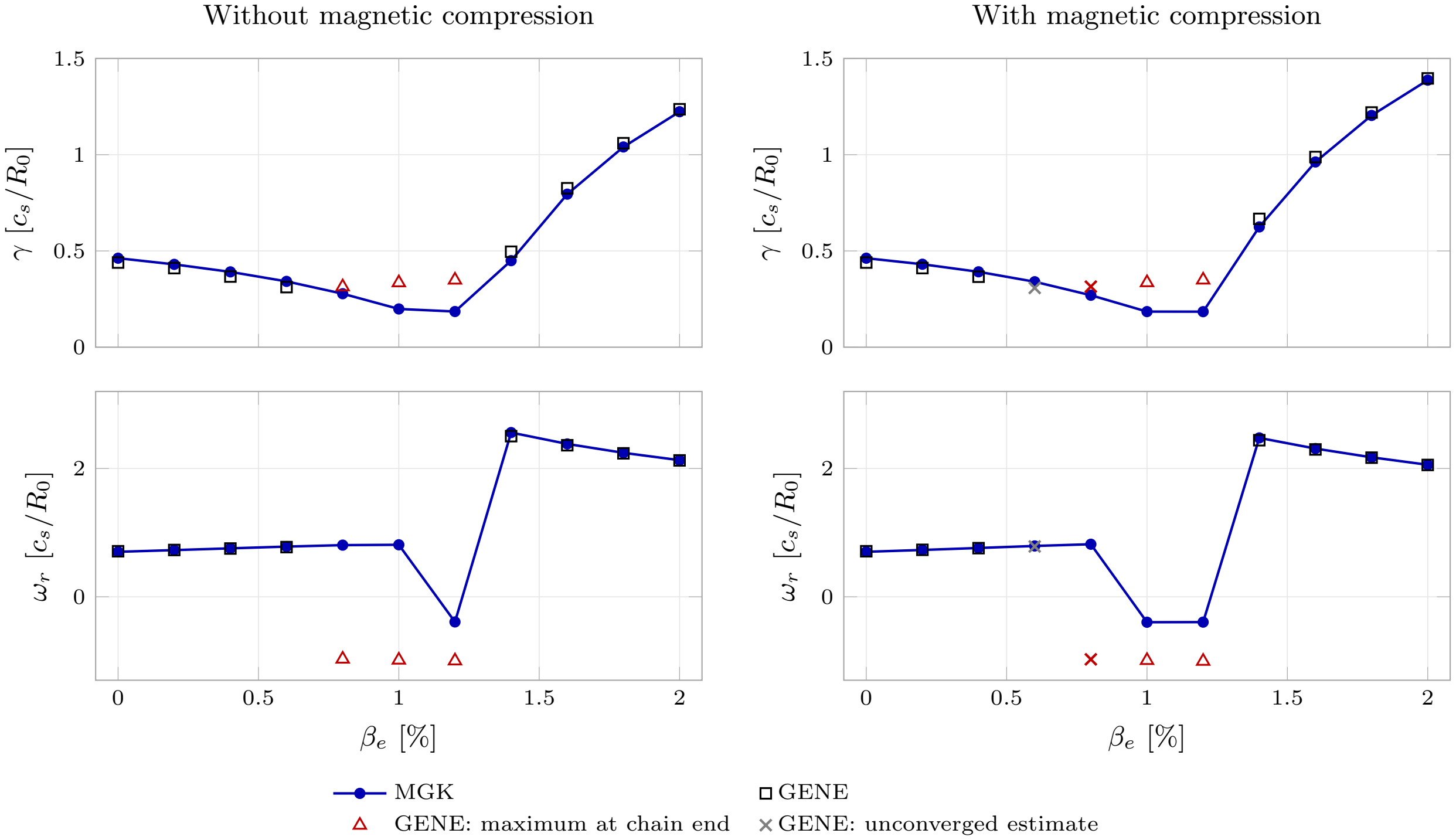
\begin{figure*}[tbp]\centering
% Cyclone base case at k_theta rho_s = 0.25, without and with magnetic compression.
\begin{tikzpicture}
\begin{groupplot}[paper, height=0.27\textwidth, xlabel={$\beta_e\ [\%]$}, xmin=-0.08, xmax=2.08,
    xtick={0,0.5,1,1.5,2}, group style={group size=2 by 2, horizontal sep=1.6cm, vertical sep=0.5cm,
    xlabels at=edge bottom, xticklabels at=edge bottom}]
\nextgroupplot[title={Without magnetic compression}, ylabel={$\gamma\ [c_s/R_0]$}, ymin=0, ymax=1.5,
    legend to name=leg:cbcbeta, legend columns=2]
  \addlegendimage{mgk curve, mark size=1.4pt}
  \addlegendimage{gene}
  \addlegendimage{chain end}
  \addlegendimage{not converged}
  \legend{MGK, GENE, GENE: maximum at chain end,
          GENE: unconverged estimate}
  \betaseries{apar}{gamma}
\nextgroupplot[title={With magnetic compression}, ylabel={$\gamma\ [c_s/R_0]$}, ymin=0, ymax=1.5]
  \betaseries{apbp}{gamma}
  \betafits{gamma}
\nextgroupplot[ylabel={$\omega_r\ [c_s/R_0]$}, ymin=-1.3, ymax=3.2]
  \betaseries{apar}{omega}
\nextgroupplot[ylabel={$\omega_r\ [c_s/R_0]$}, ymin=-1.3, ymax=3.2]
  \betaseries{apbp}{omega}
  \betafits{omega}
\end{groupplot}
\end{tikzpicture}\\[2pt]
\pgfplotslegendfromname{leg:cbcbeta}
\caption{Effect of magnetic compression $\delta B_\parallel$ in the Cyclone base case ($k_\theta\rho_s=0.25$).
Growth rate (top) and real frequency (bottom) of the leading mode without (left) and with (right)
$\delta B_\parallel$. Triangles mark GENE modes peaking at the ends of the $N_x=15$ chain; crosses denote
unconverged late-time estimates.}\label{fig:cbc-beta}
\end{figure*}

At finite $\beta_e$, parallel current $J_\parallel \propto k_\perp^2 A_\parallel$ extends beyond the peak of
$A_\parallel$ because $k_\perp^2$ grows with $|\theta|$ via magnetic shear; we therefore take $L_\theta=15\pi$
(361 parallel points) to match GENE's $N_x=15$ chain. As $\beta_e$ increases (Fig.~\ref{fig:cbc-beta}), the ITG
mode is stabilized ($\beta_e\le0.6\%$), gives way to a competing electron-direction TEM across
$\beta_e=0.8$--1.2\%, and transitions to a KBM by $\beta_e=1.4\%$. Across the KBM regime ($\beta_e=1.6$--2.0\%),
retaining $\delta B_\parallel$ strongly destabilizes the mode, raising $\gamma$ by 13--21\% in MGK and 13--20\%
in GENE---far exceeding the inter-code difference. Real frequencies agree within 0.9\%, eigenfunction overlaps
at $\beta_e=2\%$ reach 0.9998 in $\phi$ and 0.9999 in $A_\parallel$, and doubling $N_{v_\parallel}$ in GENE to
96 (at $\delta B_\parallel=0$) narrows the remaining growth-rate difference to 1.2\% at $\beta_e=1.6\%$ and
0.1\% at 2.0\%.

% =====================================================================================================
\section{W7-X high-mirror configuration}\label{sec:high-mirror}

The W7-X high-mirror flux tube has weak negative shear ($\hat s=-0.105$) and 33 magnetic wells over six poloidal
turns. We first compare electrostatic ITG and TEM spectra against published GENE and stella results
\cite{gonzalezjerez2022} (in units of $v_{\mathrm{th},i}/a$ and $1/\rho_i$, where
$v_{\mathrm{th},i}=(2T_i/m_i)^{1/2}$), using 385 parallel points, 24 passing pitches, and nominally 24 bounce
points per well (16 speeds and 6 trapped pitches per well for ITG; 24 speeds and 12 trapped pitches for TEM). We
then retain $\phi$, $A_\parallel$, and $\delta B_\parallel$ to resolve KBM--drift-wave competition. Relative
differences are defined as $\Delta\gamma = (\gamma_{\rm MGK}-\gamma_{\rm ref})/\gamma_{\rm ref}$, with
$\Delta\omega_r$ analogous and $\delta = |\omega_{\rm MGK}-\omega_{\rm ref}|/|\omega_{\rm ref}|$.

\subsection{Ion-temperature-gradient modes}\label{sec:high-mirror-itg}
\begin{figure*}[tbp]\centering
% W7-X high-mirror ITG modes at varying binormal and radial wavenumber.
\begin{tikzpicture}
\begin{groupplot}[paper, height=0.27\textwidth,
    group style={group size=2 by 2, horizontal sep=1.6cm, vertical sep=0.4cm, x descriptions at=edge bottom}]
\nextgroupplot[title={Binormal wavenumber, $k_x=0$}, ylabel={$\gamma\ [v_{\mathrm{th},i}/a]$},
    legend to name=leg:itg, legend columns=3]
  \esseries{itg_ky}{gamma}
  \eslegend
\nextgroupplot[title={Radial wavenumber, $k_y\rho_i=2.1$}]
  \esseries{itg_kx}{gamma}
\nextgroupplot[xlabel={$k_y\rho_i$}, ylabel={$\omega_r\ [v_{\mathrm{th},i}/a]$}]
  \esseries{itg_ky}{omega}
\nextgroupplot[xlabel={$k_x\rho_i$}]
  \esseries{itg_kx}{omega}
\end{groupplot}
\end{tikzpicture}\\[2pt]
\pgfplotslegendfromname{leg:itg}
\caption{Electrostatic ITG modes in W7-X high mirror: growth rates (top) and real frequencies (bottom) versus
$k_y$ at $k_x=0$ (left) and $k_x$ at $k_y\rho_i=2.1$ (right). GENE and stella data are from
Ref.~\onlinecite{gonzalezjerez2022}. The dominant-branch switch near $k_y\rho_i=1.5$ is far clearer in $\omega_r$
than in $\gamma$.}\label{fig:itg}
\end{figure*}
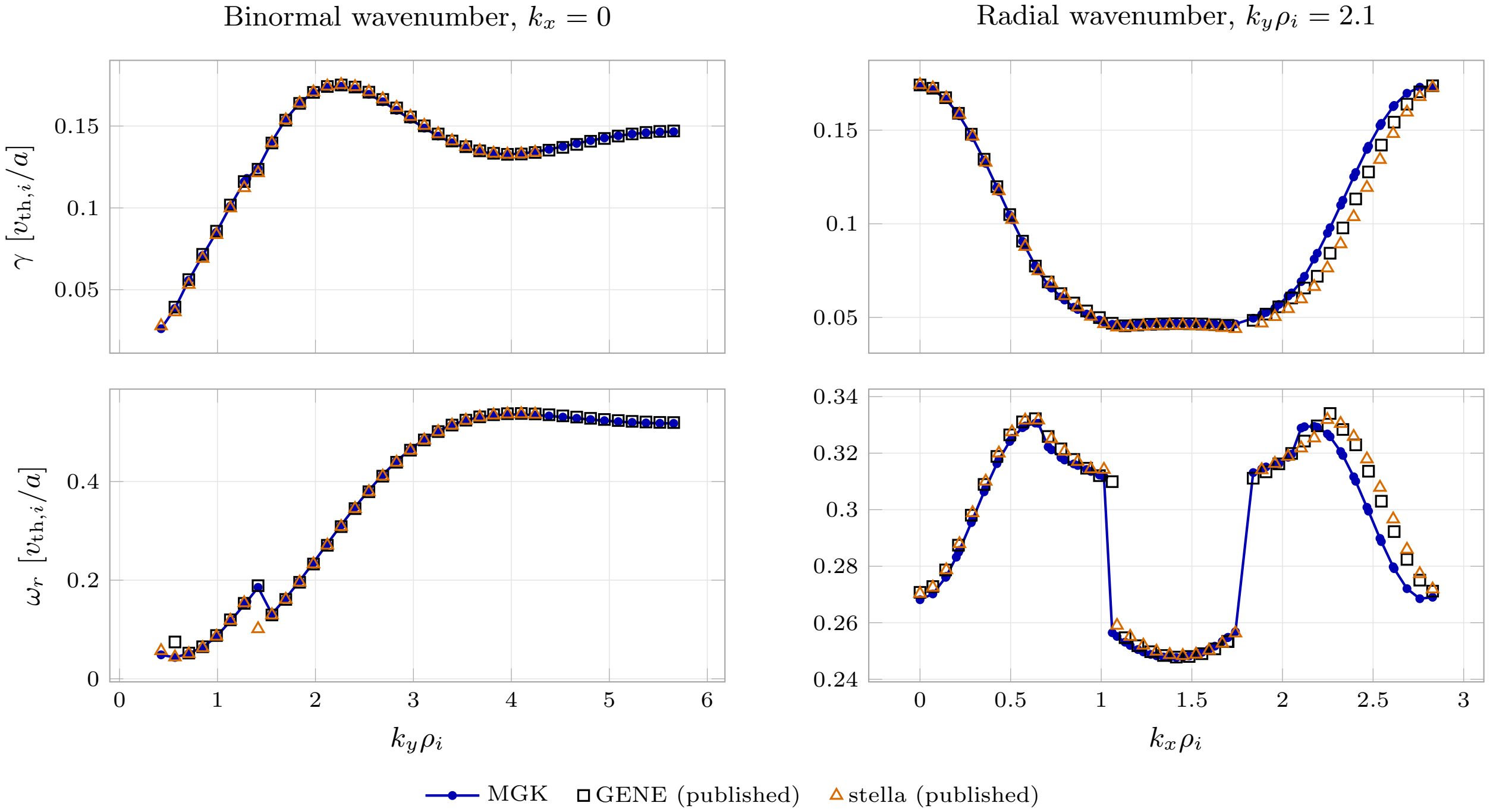

With kinetic deuterium ions, adiabatic electrons, $a/L_n=1$, and $a/L_{T_i}=3$, Fig.~\ref{fig:itg} shows the
$k_y$ scan ($k_x=0$) and $k_x$ scan ($k_y\rho_i=2.1$). Across the 37 $k_y$ points shared with published GENE,
the mean $|\Delta\gamma|$ is 0.49\% (maximum 1.97\%) and median $|\Delta\omega_r|$ is 0.47\%; across the 28
points shared with stella, mean $|\Delta\gamma|$ is 1.41\%. All three codes capture a dominant-branch transition
between $k_y\rho_i=1.41$ and 1.56 that appears much more sharply in $\omega_r$ than in $\gamma$. At the single
outlier $k_y\rho_i=0.566$, MGK and GENE agree within 2\% in $\gamma$ yet differ by 42\% in $\omega_r$, whereas
MGK and stella agree within 1.9\% in $\omega_r$, indicating that GENE landed on a competing branch.

In the $k_x$ scan, complex frequencies match published GENE within 1.2\% below $k_x\rho_i=1.95$ (except near the
crossing at $k_x\rho_i=1.06$). Where the growth rate weakens at high $k_x$, MGK exceeds published GENE by up to
17\%; rerunning GENE at $k_x\rho_i=2.19$ and 2.47 with refined grids ($N_\theta=1536$, $N_x=5$,
$N_{v_\parallel}=36$, $N_\mu=24$) raises GENE's growth rates from 0.0720 and 0.1277 to 0.0841 and 0.1414,
reducing $\Delta\gamma$ to $+0.18\%$ and $+0.03\%$ (and $|\Delta\omega_r|\le0.12\%$). Notably, single-branch
continuation along $k_y$ recovers the fastest root at only 32 of 40 wavenumbers (with the tracked branch still
growing at 74--99\% of the dominant rate over $k_y\rho_i=0.57$--1.56), whereas multi-branch tracking recovers
all 40 $k_y$ and 76 $k_x$ dominant roots to within $10^{-4}$.

\subsection{Trapped-electron modes}\label{sec:high-mirror-tem}
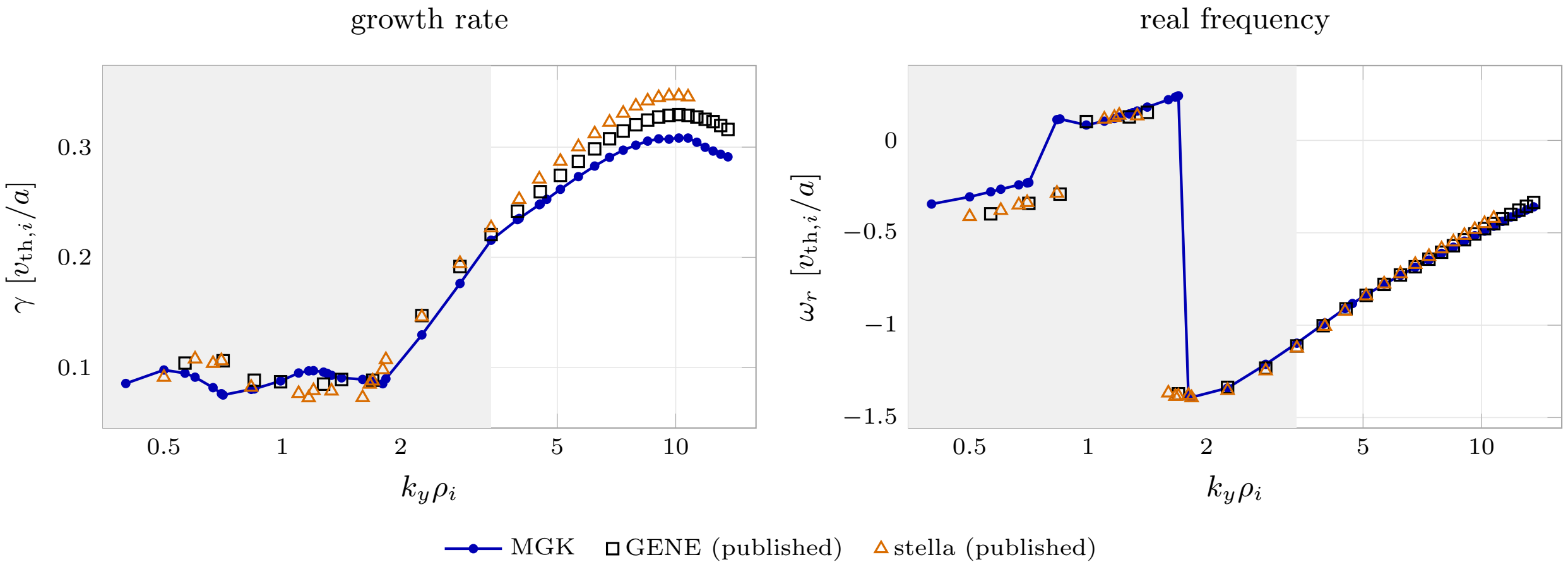
\begin{figure*}[tbp]\centering
% Density-gradient-driven modes. The shaded region is excluded from the frequency comparison.
\begin{tikzpicture}
\begin{groupplot}[paper, xlabel={$k_y\rho_i$}, xmode=log, xmin=0.35, xmax=16, xtick={0.5,1,2,5,10},
    xticklabels={0.5,1,2,5,10}, group style={group size=2 by 1, horizontal sep=1.6cm}]
\nextgroupplot[title={growth rate}, ylabel={$\gamma\ [v_{\mathrm{th},i}/a]$}, legend to name=leg:tem, legend columns=3]
  \fill[gray!12] (rel axis cs:0,0) rectangle ({axis cs:3.39,0}|-{rel axis cs:0,1});
  \esseries{tem_ky}{gamma}
  \eslegend
\nextgroupplot[title={real frequency}, ylabel={$\omega_r\ [v_{\mathrm{th},i}/a]$}]
  \fill[gray!12] (rel axis cs:0,0) rectangle ({axis cs:3.39,0}|-{rel axis cs:0,1});
  \esseries{tem_ky}{omega}
\end{groupplot}
\end{tikzpicture}\\[2pt]
\pgfplotslegendfromname{leg:tem}
\caption{Density-gradient-driven modes in W7-X high mirror ($a/L_n=3$, flat $T$). Positive $\omega_r$ marks
ion-direction propagation at intermediate wavelengths. The shaded region ($k_y\rho_i<3.39$) is excluded from
quantitative comparisons; GENE and stella values are from Ref.~\onlinecite{gonzalezjerez2022}.}\label{fig:tem}
\end{figure*}

With kinetic protons and electrons ($m_i/m_e=1836.15$), flat temperature profiles, and $a/L_n=3$ at $k_x=0$, the
dominant mode propagates in the electron direction at short wavelengths and switches direction twice toward
longer wavelengths, with an ion-direction mode dominating near $k_y\rho_i=0.83$--0.85 and two branches competing
near 1.6--1.7 (Fig.~\ref{fig:tem}). Quantitative comparison is restricted to $k_y\rho_i\ge3.39$, because modes
at $k_y\rho_i=0.5$--0.85 reach 20--22\% of peak amplitude at the tube ends and intermediate wavelengths near
$k_y\rho_i=2.26$--2.83 remain sensitive to speed and pitch grids.

Across the 19 wavenumbers at $k_y\rho_i\ge3.39$, MGK growth rates lie 2.3--8.3\% below published GENE values
(mean 5.9\%, median $|\Delta\omega_r|=1.38\%$). Refining GENE from $N_{v_\parallel}=128$ to 256 while removing
parallel hyperdiffusion ($N_\theta=512$) lowers GENE growth rates by 1.2--5.5\% at $k_y\rho_i=4.70$, 7.92, and
11.31, narrowing $\Delta\gamma$ against MGK to $-1.20\%$, $-0.26\%$, and $+2.26\%$; at $k_y\rho_i=11.31$,
however, $|\omega_r|$ remains 7.75\% larger in MGK. Across the full 46-point scan, one-sided continuation from
large $k_y$ captures only 26 dominant roots, whereas initializing multi-branch tracking from both ends recovers
all 46.

\subsection{Kinetic ballooning modes and branch competition}\label{sec:high-mirror-kbm}
To examine KBM--drift-wave competition \cite{aleynikova2018,mulholland2023}, we retain $\phi$, $A_\parallel$,
and $\delta B_\parallel$ with kinetic protons and electrons ($T_i=T_e$, $a/L_n=1$, $a/L_{T_i}=a/L_{T_e}=3$),
normalizing to $c_s/a$ and $1/\rho_s$. We scan $\beta_e$ in the field equations at fixed geometry (keeping the
equilibrium pressure gradient in the curvature drift fixed at $-\beta'=0.106$), isolating electromagnetic
coupling. MGK uses 257 parallel points over $12\pi$, 8 speeds, 16 passing pitches, and nominally 4 trapped
pitches and 16 bounce points per well; GENE connects $N_x=5$ radial wavenumbers ($N_\theta=1024$,
$N_{v_\parallel}=48$).

\begin{figure*}[tb]\centering
% Electromagnetic spectrum in W7-X high mirror at electron beta 4% and 3%.
\begin{tikzpicture}
\begin{groupplot}[paper, width=0.335\textwidth, height=0.3\textwidth, xlabel={$k_y\rho_s$}, xmin=0, xmax=1.05,
    group style={group size=3 by 1, horizontal sep=1.3cm}]
\nextgroupplot[title={(a) Growth rate}, ylabel={$\gamma\ [c_s/a]$}, legend to name=leg:kbmky, legend columns=3]
  % The electron-direction mode at ky rho_s = 1 is shown only in the growth-rate panel.
  \addplot[beta4, mark=*, mark size=1.2pt] table[x=ky, y=gamma] {\figdata/kbm_ky_b4_mgk.dat};
  \addplot[beta4, only marks, mark=square, mark size=2.4pt, mark options={line width=0.7pt}]
    table[x=ky, y=gamma] {\figdata/kbm_ky_b4_gene.dat};
  \addlegendimage{black, only marks, mark=x, mark size=2.4pt}
  \addplot[beta3, mark=*, mark size=1.2pt] table[x=ky, y=gamma] {\figdata/kbm_ky_b3_mgk.dat};
  \addplot[beta3, only marks, mark=square, mark size=2.4pt, mark options={line width=0.7pt}]
    table[x=ky, y=gamma] {\figdata/kbm_ky_b3_gene.dat};
  \addlegendimage{gray, only marks, mark=triangle*, mark size=2.4pt}
  \addlegendimage{black, only marks, mark=*, mark size=1.5pt}
  \addlegendimage{black, only marks, mark=diamond, mark size=2.3pt, mark options={line width=0.7pt}}
  \addplot[black, only marks, mark=x, mark size=2.4pt, forget plot]
    table[x=ky, y=gamma] {\figdata/kbm_ky_b4_track.dat};
  \addplot[black, only marks, mark=x, mark size=2.4pt, forget plot]
    table[x=ky, y=gamma] {\figdata/kbm_ky_b3_track.dat};
  \addplot[gray, only marks, mark=triangle*, mark size=2.4pt, forget plot]
    table[x=ky, y=gamma] {\figdata/kbm_ky_b3_other.dat};
  \legend{MGK $\beta_e=4\%$, GENE $\beta_e=4\%$, KBM continuation,
          MGK $\beta_e=3\%$, GENE $\beta_e=3\%$, Odd electron-direction mode,
          $\Delta\gamma$ in (c), $\Delta\omega_r$ in (c)}
\nextgroupplot[title={(b) Real frequency}, ylabel={$\omega_r\ [c_s/a]$}]
  \addplot[beta4, mark=*, mark size=1.2pt] table[x=ky, y=omega] {\figdata/kbm_ky_b4_mgk.dat};
  \addplot[beta4, only marks, mark=square, mark size=2.4pt, mark options={line width=0.7pt}]
    table[x=ky, y=omega] {\figdata/kbm_ky_b4_gene.dat};
  \addplot[beta3, mark=*, mark size=1.2pt] table[x=ky, y=omega] {\figdata/kbm_ky_b3_mgk.dat};
  \addplot[beta3, only marks, mark=square, mark size=2.4pt, mark options={line width=0.7pt}]
    table[x=ky, y=omega] {\figdata/kbm_ky_b3_gene.dat};
  \addplot[black, only marks, mark=x, mark size=2.4pt] table[x=ky, y=omega] {\figdata/kbm_ky_b4_track.dat};
  \addplot[black, only marks, mark=x, mark size=2.4pt] table[x=ky, y=omega] {\figdata/kbm_ky_b3_track.dat};
\nextgroupplot[title={(c) Difference from GENE}, ylabel={$\Delta\ [\%]$}]
  \fill[gray!12] (axis cs:0,-1) rectangle (axis cs:1.05,1);
  \draw[gray!60, line width=0.4pt] (axis cs:0,0) -- (axis cs:1.05,0);
  \addplot[draw=none, forget plot] coordinates {(0.5,-2) (0.5,2)};
  \addplot[beta4, only marks, mark=*, mark size=1.5pt] table[x=ky, y=dgamma] {\figdata/kbm_ky_b4_dev.dat};
  \addplot[beta4, only marks, mark=diamond, mark size=2.3pt, mark options={line width=0.7pt}]
    table[x=ky, y=domega] {\figdata/kbm_ky_b4_dev.dat};
  \addplot[beta3, only marks, mark=*, mark size=1.5pt] table[x=ky, y=dgamma] {\figdata/kbm_ky_b3_dev.dat};
  \addplot[beta3, only marks, mark=diamond, mark size=2.3pt, mark options={line width=0.7pt}]
    table[x=ky, y=domega] {\figdata/kbm_ky_b3_dev.dat};
\end{groupplot}
\end{tikzpicture}\\[2pt]
\pgfplotslegendfromname{leg:kbmky}\\[6pt]
% Fixed high-mirror equilibrium at ky rho_s = 0.3. The competing frequency is given in Sec. V C.
\begin{tikzpicture}
\begin{groupplot}[paper, xlabel={$\beta_e\ [\%]$}, group style={group size=2 by 1, horizontal sep=1.6cm}]
\nextgroupplot[title={(d) Growth rate at $k_y\rho_s=0.3$}, ylabel={$\gamma\ [c_s/a]$}, ymode=log,
    ymin=0.07, ymax=2.3, ytick={0.1,0.2,0.5,1,2}, yticklabels={$0.1$,$0.2$,$0.5$,$1$,$2$},
    legend to name=leg:kbmbeta, legend columns=3]
  \addplot[mgk curve, mark size=1.25pt, restrict x to domain=1:2, filter discard warning=false]
    table[x=beta, y=gamma] {\figdata/kbm_beta_mgk.dat};
  \addplot[mgk curve, mark size=1.25pt, restrict x to domain=2.5:4, filter discard warning=false, forget plot]
    table[x=beta, y=gamma] {\figdata/kbm_beta_mgk.dat};
  \addplot[second mode, mark size=1.7pt] coordinates {(2,0.11465)};
  \addplot[gray!80!black, only marks, mark=x, mark size=2.2pt] table[x=beta, y=gamma] {\figdata/kbm_beta_gene2.dat};
  \addplot[black, only marks, mark=square*, mark size=1.6pt] table[x=beta, y=gamma] {\figdata/kbm_beta_gene48.dat};
  \addplot[orange!85!black, only marks, mark=square, mark size=2.6pt, mark options={line width=0.7pt}]
    table[x=beta, y=gamma] {\figdata/kbm_beta_gene96.dat};
  \node[font=\scriptsize, text=blue!65!black] at (axis cs:1.5,0.153) {ITG-like};
  \node[font=\scriptsize, text=blue!65!black] at (axis cs:3.5,0.83) {KBM};
  \legend{MGK: dominant mode, MGK: slower-growing mode at $2\%$, GENE: late-time estimate at $2\%$,
          GENE $N_{v_\parallel}=48$, GENE $N_{v_\parallel}=96$}
\nextgroupplot[title={(e) Real frequency at $k_y\rho_s=0.3$}, ylabel={$\omega_r\ [c_s/a]$}]
  \addplot[mgk curve, mark size=1.25pt, restrict x to domain=1:2, filter discard warning=false]
    table[x=beta, y=omega] {\figdata/kbm_beta_mgk.dat};
  \addplot[mgk curve, mark size=1.25pt, restrict x to domain=2.5:4, filter discard warning=false, forget plot]
    table[x=beta, y=omega] {\figdata/kbm_beta_mgk.dat};
  \addplot[second mode] coordinates {(2,0.76107)};
  \addplot[black, only marks, mark=square*, mark size=1.6pt] table[x=beta, y=omega] {\figdata/kbm_beta_gene48.dat};
  \addplot[orange!85!black, only marks, mark=square, mark size=2.6pt, mark options={line width=0.7pt}]
    table[x=beta, y=omega] {\figdata/kbm_beta_gene96.dat};
  \addplot[gray!80!black, only marks, mark=x, mark size=2.2pt] table[x=beta, y=omega] {\figdata/kbm_beta_gene2.dat};
\end{groupplot}
\end{tikzpicture}\\[2pt]
\pgfplotslegendfromname{leg:kbmbeta}
\caption{Competing electromagnetic modes in W7-X high mirror. (a)--(c) Growth rates, real frequencies, and
relative differences from GENE at $\beta_e=3\%$ and 4\%; crosses continue the ballooning branch, the triangle
marks the extended odd mode at $(k_y\rho_s,\beta_e)=(1,3\%)$ excluded from comparison, and shading spans
$\pm1\%$. (d),(e) $\beta_e$ scan at $k_y\rho_s=0.3$: the break separates ITG-like and KBM regimes, and the open
circle at 2\% marks the slower-growing coexisting root near the unconverged GENE estimate (cross).}
\label{fig:kbm}
\end{figure*}
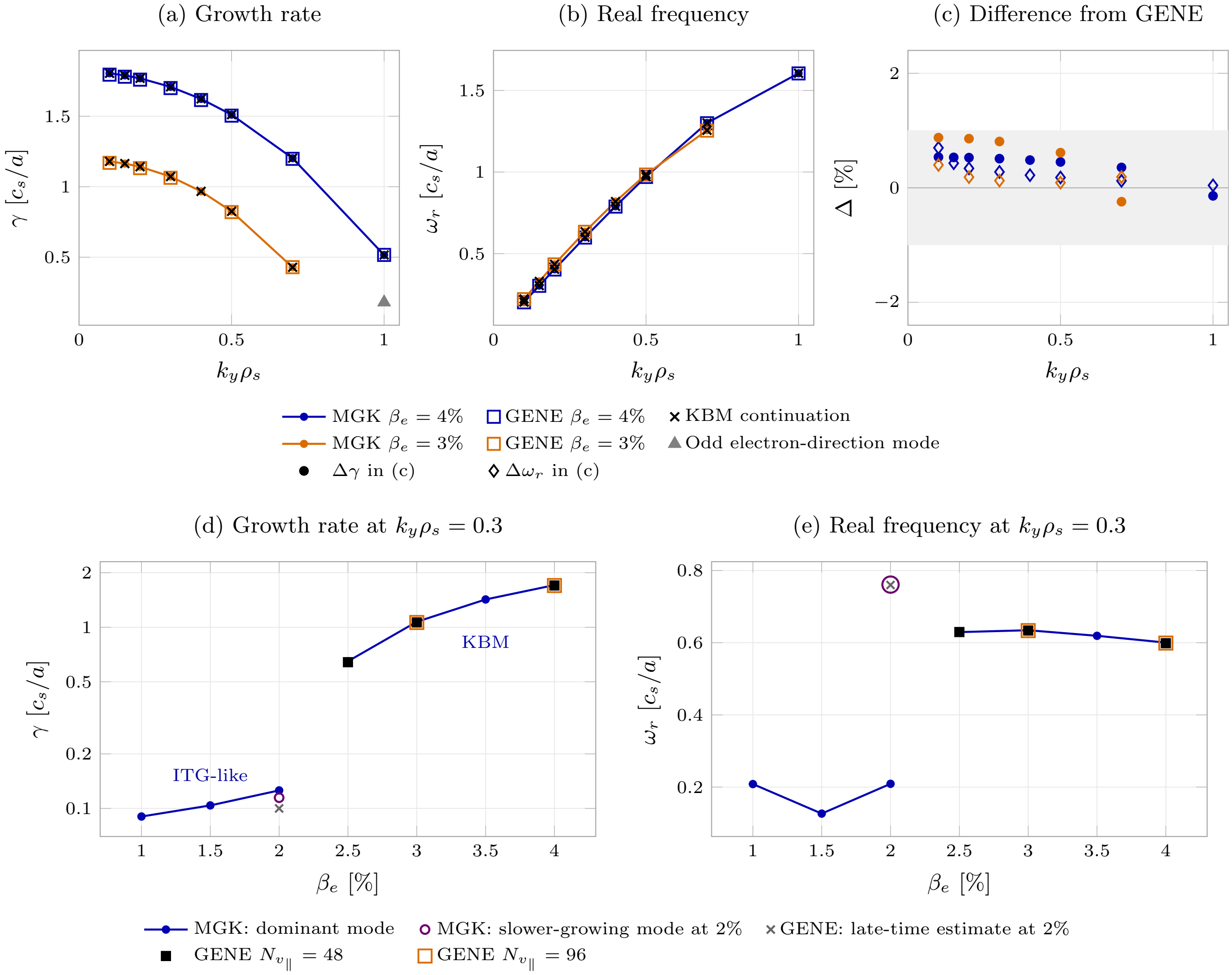

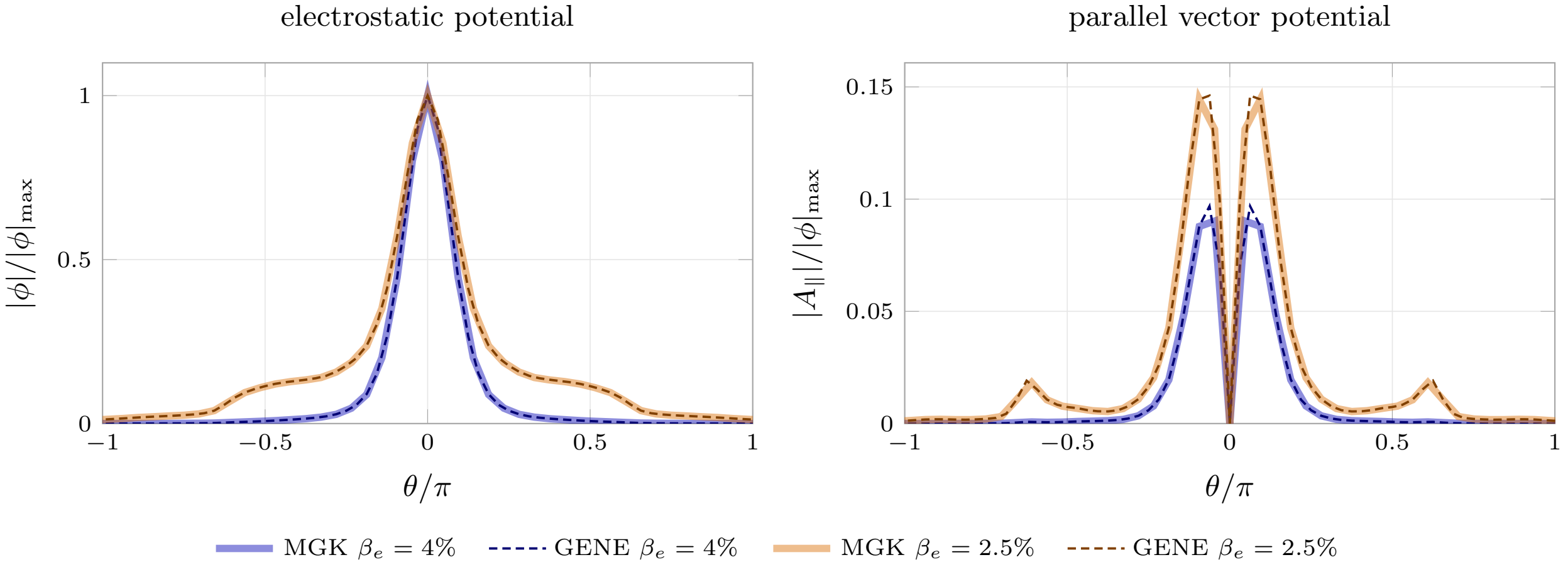
\begin{figure*}[tb]\centering
% Parallel structure of KBMs at ky rho_s = 0.3, normalized by peak potential.
% Outside |theta| <= pi both fields stay below 1.1% of the phi peak, so one poloidal turn is shown.
\begin{tikzpicture}
\begin{groupplot}[paper, xlabel={$\theta/\pi$}, xmin=-1, xmax=1, ymin=0, restrict x to domain=-1.05:1.05,
    group style={group size=2 by 1, horizontal sep=1.6cm}]
\nextgroupplot[title={electrostatic potential}, ylabel={$|\phi|/|\phi|_{\max}$}, legend to name=leg:kbmmode,
    legend columns=4]
  \addplot[beta4, mgk mode] table[x=theta, y=phi] {\figdata/kbm_mode_b4_mgk.dat};
  \addplot[blue!45!black, gene mode] table[x=theta, y=phi] {\figdata/kbm_mode_b4_gene.dat};
  \addplot[beta3, mgk mode] table[x=theta, y=phi] {\figdata/kbm_mode_b2p5_mgk.dat};
  \addplot[orange!50!black, gene mode] table[x=theta, y=phi] {\figdata/kbm_mode_b2p5_gene.dat};
  \legend{MGK $\beta_e=4\%$, GENE $\beta_e=4\%$, MGK $\beta_e=2.5\%$, GENE $\beta_e=2.5\%$}
\nextgroupplot[title={parallel vector potential}, ylabel={$|A_\parallel|/|\phi|_{\max}$}]
  \addplot[beta4, mgk mode] table[x=theta, y=apar] {\figdata/kbm_mode_b4_mgk.dat};
  \addplot[blue!45!black, gene mode] table[x=theta, y=apar] {\figdata/kbm_mode_b4_gene.dat};
  \addplot[beta3, mgk mode] table[x=theta, y=apar] {\figdata/kbm_mode_b2p5_mgk.dat};
  \addplot[orange!50!black, gene mode] table[x=theta, y=apar] {\figdata/kbm_mode_b2p5_gene.dat};
\end{groupplot}
\end{tikzpicture}\\[2pt]
\pgfplotslegendfromname{leg:kbmmode}
\caption{KBM eigenfunctions $|\phi|$ (left) and $|A_\parallel|$ (right), normalized to peak $|\phi|$, over the
central poloidal turn at $k_y\rho_s=0.3$ for $\beta_e=4\%$ and 2.5\% in W7-X high mirror. Outside $|\theta|\le\pi$,
both fields fall below 1.1\% of peak $|\phi|$. Thick translucent lines denote MGK and thin dashed lines GENE.}
\label{fig:kbmmode}
\end{figure*}

At $\beta_e=3\%$ and 4\%, KBMs propagate in the ion diamagnetic direction with even $\phi$ peaking at $\theta=0$,
odd $A_\parallel$, and $\max|A_\parallel|/\max|\phi|=0.086$--0.126. Across all 13 converged $(k_y,\beta_e)$ pairs
[Fig.~\ref{fig:kbm}(a)--(c)], MGK agrees with GENE within 0.88\% in $\gamma$ and 0.70\% in $\omega_r$. At
$k_y\rho_s=0.3$, the eigenfunctions for $\beta_e=2.5\%$ and 4\% are tightly localized in the central poloidal
turn (Fig.~\ref{fig:kbmmode}), matching GENE across 129 common points to within $1.3\times10^{-3}$ in $|\phi|$
and $2\times10^{-4}$ in $|A_\parallel|$ relative to peak $|\phi|$.

\emph{Mode competition at $\beta_e=2\%$.} At fixed $k_y\rho_s=0.3$, the leading mode switches from ITG-like
($\beta_e\le2\%$) to KBM ($\beta_e\ge2.5\%$) [Fig.~\ref{fig:kbm}(d),(e)], with KBM growth rates agreeing with
GENE within 1.17\% at $\beta_e=2.5\%$ and 0.51--0.81\% at 3--4\%. Directly below this transition, at
$\beta_e=2\%$, MGK separates two coexisting unstable roots: $\omega_1 a/c_s = 0.76107 + 0.11465\ii$ and a
slightly faster lower-frequency mode $\omega_2 a/c_s = 0.20900 + 0.12576\ii$. Their beat period
$2\pi/|\omega_{r1}-\omega_{r2}| = 11.4\,a/c_s$ is nearly eight times shorter than their relative e-folding time
$1/|\gamma_2-\gamma_1| \simeq 90\,a/c_s$. This accounts for the persistent beating in the unconverged GENE run,
whose late-time frequency estimate ($\omega_r a/c_s\simeq0.76$) lingers near the slower branch, and confirms
that the jump between $\beta_e=2\%$ and 2.5\% represents an exchange of dominance rather than a marginal KBM
threshold.

\emph{Parallel localization and the symmetry-node pitfall.} For all 14 localized KBMs compared with GENE, all
three fields decay below $5\times10^{-4}$ of their peaks in the outermost $\pi$ of the $12\pi$ tube; doubling
the tube length to $24\pi$ (513 points, retaining magnetic shear) shifts $\gamma$ by $<0.006\%$ and $\omega_r$ by
$<0.005\%$, with complex field overlaps exceeding 0.999998. By contrast, at $(k_y\rho_s,\beta_e)=(1,3\%)$, MGK
finds two electron-direction modes of opposite parity: $\omega a/c_s = -3.8627+0.1801\ii$ (odd) and
$-3.8359+0.1845\ii$ (even). Although odd symmetry forces $\phi(\pm6\pi)=0$, $|\phi|$ still reaches 36\% of its
peak inside $|\theta|\ge5\pi$ and endpoint $|A_\parallel|$ stays at 9.5\% of its peak. Lengthening the tube to
$24\pi$ reduces the leading odd and even growth rates by 7.9\% and 8.1\% (with potential overlaps 0.889 and
0.795), and extending to $36\pi$ lowers the odd growth rate by another 18.1\%. Thus a boundary symmetry node of
$\phi$ is not evidence of localization, and we exclude this extended point from the quantitative KBM comparison.

% =====================================================================================================
\section{Extension to strong ripple and quasi-axisymmetry}\label{sec:multiwell}

To verify generality across substantially different magnetic spectra and shear, we apply the same gradient setups
at $k_x=0$ to the 149-well W7-X standard configuration (24.8 wells per turn; 577 parallel points, using 24
speeds for ITG modes) and a
three-field-period quasi-axisymmetric (QA) stellarator ($\hat s=-0.672$, 48 wells; 385 electrostatic and 289
electromagnetic points) \cite{qaEquilibrium,barnes2019stella}, retaining each equilibrium's pressure gradient in
the curvature drift. Electrostatic results are expressed in GENE reference units ($c_\mathrm{ref}/L_\mathrm{ref}$,
$1/\rho_\mathrm{ref}$) and KBMs in ($c_s/a$, $1/\rho_s$), comparing complex-frequency differences $\delta$ and
central six-turn magnitude overlaps $C_{|\phi|}$ against two-resolution GENE runs (Table~\ref{tab:multiwell}). In
W7-X standard, refining MGK from 385 to 481 parallel points shifts ITG frequencies by 2.2--4.4\% due to modular-coil
aliasing, whereas refining from 481 to 577 points changes them by at most 0.15\%, directly validating the
$N \ge m_\mathrm{geom}+16$ rule; on the 577-point grid, all six ITG modes and three KBMs match refined GENE runs
within 0.50\% with $C_{|\phi|}\ge0.99978$. In the QA equilibrium, MGK predictions were recorded blindly before
running GENE: across the five modes (of 11 tested) where two GENE resolutions converged within 1\%, ITG modes agree within
0.04--0.42\% and $\beta_e=4\%$ KBMs within 1.73--2.08\% ($C_{|\phi|}\ge0.99998$). Post-hoc tests show that
expanding GENE's velocity-space cutoffs on $(|v_\parallel|/v_{\mathrm{th},s}, \mu B_\mathrm{ref}/T_s)$ from
$(3,9)$ to $(4,14)$---closer to MGK's total-energy bound $E\le12.5\,T_s$---reduces the QA KBM discrepancies to
0.62--0.64\%. In both equilibria, TEMs remained resolution-sensitive in both codes and did not yield converged
multi-resolution references.

\begin{table*}[tb]\centering
\caption{Comparison of MGK against refined GENE runs in the W7-X standard (149 wells) and QA (48 wells, blind
predictions) configurations, reporting complex-frequency difference $\delta$ and magnitude overlap $C_{|\phi|}$
for modes with converged two-resolution GENE references.}
\label{tab:multiwell}
\footnotesize
\begin{tabular*}{\textwidth}{@{\extracolsep{\fill}}lllll@{}}\toprule
Configuration & Mode & Wavenumber and $\beta_e$ & $\delta$ [\%] & $C_{|\phi|}$\\\midrule
W7-X standard & ITG & $k_y\rho_\mathrm{ref} = 0.5, 1.0, 1.5, 2.0, 3.0, 4.0$ & 0.033--0.50 & 0.99978--0.99999\\
W7-X standard & KBM & $(k_y\rho_s,\beta_e) = (0.3,3\%),\,(0.3,4\%),\,(0.5,4\%)$ & 0.16--0.42 & 0.999996--0.999997\\
QA (blind) & ITG & $k_y\rho_\mathrm{ref} = 1.0, 1.5, 2.0$ & 0.04--0.42 & 0.99998--0.99999\\
QA (blind) & KBM & $(k_y\rho_s,\beta_e) = (0.3,4\%),\,(0.5,4\%)$ & 2.08,\,1.73$^{\,a}$ & 0.99998\\\bottomrule
\end{tabular*}\\[3pt]
\parbox{\textwidth}{\footnotesize\raggedright
$^a$Expanding GENE's velocity-space cutoffs post hoc from $(3,9)$ to $(4,14)$ reduces $\delta$ to 0.62\% and 0.64\%.}
\end{table*}

% =====================================================================================================
\section{Computational performance}\label{sec:performance}

\begin{table*}[tb]\centering
\caption{Wall-clock times (in seconds) comparing MGK on one 16\,GB GPU (NVIDIA RTX 5070 Ti), MGK on 24 CPU cores
(AMD EPYC 9354; 32 cores for high-mirror TEMs), and GENE on the same CPU cores. Points give the MGK/GENE counts.
$t_{\rm MGK}$ is the elapsed time for one subsequent continuation step (median per-mode step for multi-branch scans,
or standalone search time in the last group), $T_{\rm MGK}$ is the total MGK scan time including initial searches
and branch switches, and $t_{\rm GENE}$ is a single GENE integration time (coarser grid for QA).
The columns $t_{\rm GENE}/t_{\rm MGK}$ give the matched-point speedup over GENE, $\sum t_{\rm GENE}/T_{\rm MGK}$
compares the summed GENE runtime to the full MGK scan time, and CPU/GPU gives the MGK runtime ratio over
$T_{\rm MGK}$ (or over the summed search times in the last group).}
\label{tab:timing}
\footnotesize\setlength{\tabcolsep}{1.8pt}
\begin{tabular*}{\textwidth}{@{\extracolsep{\fill}}l@{\hspace{5pt}}lllllllll@{}}\toprule
 & Points & \multicolumn{2}{c}{$t_{\rm MGK}$ [s]} & \multicolumn{2}{c}{$T_{\rm MGK}$ [s]} & CPU/ & \multicolumn{2}{c}{$t_{\rm GENE}/t_{\rm MGK}$} & $\sum t_{\rm GENE}/T_{\rm MGK}$\\\cmidrule(lr){3-4}\cmidrule(lr){5-6}\cmidrule(lr){8-9}
Mode and scan & (M/G) & GPU & CPU & GPU & CPU & GPU & GPU & CPU & (GPU/CPU)\\\midrule
\multicolumn{10}{@{}l}{\emph{Single electrostatic branch}}\\
High-mirror ITG, $k_y\rho_i=0.42$--5.66 & 40 / -- & 0.34--0.39 & 14.3--16.4 & 76.7 & 1519 & 19.8 & -- & -- & --\\
High-mirror TEM, $k_y\rho_i=3.39$--13.58$^a$ & 22 / 3 & 1.44--1.72 & 57.6--152.7 & 287.4 & 6867 & 23.9 & 4626--5378 & 50.7--116 & 75.8 / 3.17\\[2pt]
\multicolumn{10}{@{}l}{\emph{Multiple electrostatic branches (one direction)}}\\
High-mirror ITG, $k_y\,^b$ & 40 / -- & 0.30 & 4.97 & 391.8 & 7635 & 19.5 & -- & -- & --\\
High-mirror ITG, $k_x\,^b$ & 76 / -- & 0.26 & 3.96 & 328.6 & 6018 & 18.3 & -- & -- & --\\[2pt]
\multicolumn{10}{@{}l}{\emph{Electromagnetic scans with Cayley screening}}\\
High-mirror KBM, $k_y\,^c$ & 16 / 13 & 7.5--21.8 & 64.7--194.7 & 311.4 & 2853 & 9.2 & 101--190 & 10.1--20.3 & 60 / 6.52\\
High-mirror KBM, $\beta_e\,^c$ & 7 / 3 & 9.4--16.2 & 76.3--149.7 & 279.3 & 2540 & 9.1 & 167,\,92 & 18.7,\,10.0 & 15.9 / 1.75\\
QA KBM, $k_y$ and $\beta_e\,^d$ & 7 / 3 & 21.4--30.2,\,80.6 & 127--174,\,440 & 245.3 & 1391 & 5.7 & 86,\,159 & 13.9,\,29.1 & 68 / 12.0\\[2pt]
\multicolumn{10}{@{}l}{\emph{Separate frequency search per point}}\\
QA ITG$^e$ & 6 / 5 & 122--133 & 1221--1800 & -- & 10\,171 & 12.5 & 18.0--190 & 1.33--14.1 & -- / 3.65\\
QA KBM & 3 / 3 & 219--254 & 902--1140 & -- & 3117 & 4.3 & 7.51--58.6 & 1.71--14.2 & -- / 5.34\\\bottomrule
\end{tabular*}\\[3pt]
\parbox{\textwidth}{\footnotesize\raggedright
$^a$Three GENE runs at $k_y\rho_i=4.70$, 7.92, and 11.31 ($N_\theta=512$, $N_{v_\parallel}=128$) totaled 21\,800\,s (6670--7736\,s each). CPU median step was 94.4\,s.
$^b$Total times per wavenumber were 9.8 and 4.3\,s (GPU) versus 190.9 and 79.2\,s (CPU).
$^c$Step ranges cover the 17 smooth continuation steps across both high-mirror KBM scans; four branch-switching steps took 58--138\,s (GPU) and 564--1332\,s (CPU), included in $T_{\rm MGK}$. CPU and GPU frequencies agreed within $2.1\times10^{-11}$.
$^d$The last entry in $t_{\rm MGK}$ is the more weakly growing mode at $(k_y\rho_s,\beta_e)=(0.3,3\%)$.
$^e$Five GENE integrations converged on the coarser grid (37\,127\,s total). For standalone searches, total GPU scan times were not logged separately, and CPU/GPU compares the summed search times.}
\end{table*}

Table~\ref{tab:timing} compares MGK wall-clock times on a single 16\,GB GPU (NVIDIA RTX 5070 Ti) against both
MGK and GENE on the same 24 AMD EPYC 9354 CPU cores (32 cores for high-mirror TEMs). Because the geometric
weights of trapped orbits in Eq.~\eqref{eq:schur} are independent of particle speed, the GPU backend shares
these weights across speeds, batches equal-length orbits using CuPy \cite{okuta2017cupy}, and recomputes orbit
responses on the fly rather than storing them in memory. Combined with adaptive pitch reduction, this lowers
peak W7-X standard TEM memory from 16.15 to 11.56\,GB so that all scans fit on one 16\,GB GPU, whereas storing
per-energy responses on CPU required 90.1\,GiB for W7-X standard ITG (578.2\,s for a single frequency vs.\
896\,s in GENE) and exceeded 110\,GiB for the 577-point electromagnetic calculation. On the GPU, the 57-point
W7-X standard ITG scan and 7-point KBM scan complete in 520.5\,s (2.71--2.87\,s/step) and 430.4\,s
(52--66\,s/step), respectively.

Across the matched scans in Table~\ref{tab:timing}, the GPU accelerates MGK by 18.3--19.8$\times$ on ITG
continuation scans (24 cores), 23.9$\times$ on the high-mirror TEM scan (32 cores), 12.5$\times$ on standalone
QA ITG searches (24 cores), and 4.3--9.2$\times$ on electromagnetic scans (24 cores), while reproducing CPU
electromagnetic frequencies to within $2.1\times10^{-11}$. On the 16-point W7-X high-mirror electromagnetic
$k_y$ scan---including generalized Cayley dominance screening at every point---MGK finishes in 311.4\,s on one
GPU and 2853\,s on 24 CPU cores, compared with 18\,610\,s for the 13 converged GENE integrations on those same
24 cores. Smooth continuation steps in this scan run 101--190$\times$ faster on one GPU (and 10.1--20.3$\times$
faster on 24 CPU cores) than GENE at matched wavenumbers, and across all 37 electromagnetic scan positions in
the three equilibria the Cayley screen detected no faster-growing mode.

% =====================================================================================================
\section{Conclusions}\label{sec:conclusions}

We have extended the orbit-invariant gyrokinetic eigenvalue solver MGK to three-dimensional stellarator flux
tubes with many magnetic wells. Partitioning trapped velocity space by connected orbit families and
parameterizing trajectories in physical bounce time resolves shallow wells and logarithmic slow passage across
interior field maxima while preserving a one-dimensional kinetic equation along each orbit. For electromagnetic
perturbations, differentiating the complete gyroaveraged field along each orbit makes the $h_s\to g_s$
transformation commute with discretization, preserving parallel current cancellation and eliminating the cluster
of spurious zero-gradient modes produced by separate factor differentiation.

Across electrostatic and electromagnetic scans in W7-X high mirror, multi-branch continuation paired with
generalized Cayley screening avoids missed instabilities and reveals coexisting branches directly. At
$k_y\rho_s=0.3$ and $\beta_e=2\%$, separating two competing modes with close growth rates and distinct real
frequencies explains the beating in GENE initial-value runs and identifies the transition into localized KBMs as
an exchange of dominance rather than a marginal KBM threshold. Parallel-length tests further demonstrate that a
boundary symmetry node of an odd potential $\phi$ does not establish localization: reliable verification
requires decay of all three fields near the ends together with stability under tube lengthening.

Future work will focus on clarifying the residual trapped-electron discrepancies observed at short wavelengths
and strong ripple, and on extending MGK from single-$k_x$ periodic tubes to coupled radial wavenumbers under
twist-and-shift boundary conditions so that radially extended modes can be treated directly.

\bibliographystyle{aipnum4-2}
\bibliography{refs}

\end{document}